\documentclass[11pt,letterpaper]{article}
\usepackage[margin=1in]{geometry}
\usepackage{amsmath, amsfonts, amssymb, amsthm}
\usepackage{cite}

\usepackage[dvipsnames]{xcolor}
\usepackage{bbm}
\usepackage{tikz} 
\usepackage{graphicx}
\usepackage{authblk}
\usepackage{caption}
\usepackage{subcaption}
\usepackage{placeins}

\usepackage{complexity}

\usepackage{epstopdf}
\usepackage{wrapfig}
\usepackage{hyperref}

\usepackage{xcolor}
\usepackage{tikz} 

\usepackage{graphicx}
\usepackage{caption}
\usepackage{subcaption}
\usepackage{mathtools}
\usepackage{mathrsfs}

\usepackage{listings}
\usepackage[framed, numbered]{matlab-prettifier}

\usepackage{hyperref}
\usepackage[shortlabels]{enumitem}

\usepackage{algorithm}
\usepackage{algpseudocode}

\usepackage{booktabs}
\usetikzlibrary{arrows.meta,calc,positioning,fit,backgrounds}

\newcommand{\zo}{\{0,1\}}

\DeclareMathOperator{\Dec}{\mathsf{Dec}}

\DeclareMathOperator{\Sim}{\mathsf{Sim}}

\DeclareMathOperator{\Var}{\mathsf{var}}

\theoremstyle{definition}

\newtheorem*{definition}{Definition}

\theoremstyle{plain}  
\newtheorem{theorem}{Theorem}
\newtheorem{lemma}[theorem]{Lemma}
\newtheorem{proposition}[theorem]{Proposition}
\newtheorem{corollary}[theorem]{Corollary}

\newtheorem{claim}[theorem]{Claim}

\theoremstyle{remark}  

\newtheorem{remark}[theorem]{Remark}

\def\ddefloop#1{\ifx\ddefloop#1\else\ddef{#1}\expandafter\ddefloop\fi}

\def\ddef#1{\expandafter\def\csname bb#1\endcsname{\ensuremath{\mathbb{#1}}}}
\ddefloop ABCDEFGHIJKLMNOPQRSTUVWXYZ\ddefloop

\def\ddef#1{\expandafter\def\csname c#1\endcsname{\ensuremath{\mathcal{#1}}}}
\ddefloop ABCDEFGHIJKLMNOPQRSTUVWXYZ\ddefloop

\def\ddef#1{\expandafter\def\csname tt#1\endcsname{\ensuremath{\mathtt{#1}}}}
\ddefloop ABCDEFGHIJKLMNOPQRSTUVWXYZ\ddefloop

\def\ddef#1{\expandafter\def\csname scr#1\endcsname{\ensuremath{\mathscr{#1}}}}
\ddefloop ABCDEFGHIJKLMNOPQRSTUVWXYZ\ddefloop

\def\ddef#1{\expandafter\def\csname v#1\endcsname{\ensuremath{\boldsymbol{#1}}}}
\ddefloop ABCDEFGHIJKLMNOPQRSTUVWXYZabcdefghijklmnopqrstuvwxyz\ddefloop

\def\ddef#1{\expandafter\def\csname v#1\endcsname{\ensuremath{\boldsymbol{\csname #1\endcsname}}}}
\ddefloop {alpha}{beta}{gamma}{delta}{epsilon}{varepsilon}{zeta}{eta}{theta}{vartheta}{iota}{kappa}{lambda}{mu}{nu}{xi}{pi}{varpi}{rho}{varrho}{sigma}{varsigma}{tau}{upsilon}{phi}{varphi}{chi}{psi}{omega}{Gamma}{Delta}{Theta}{Lambda}{Xi}{Pi}{Sigma}{varSigma}{Upsilon}{Phi}{Psi}{Omega}{ell}\ddefloop

\newcommand{\F}{{\mathbb{F}}}

\newcommand{\N}{{\mathbb{N}}}
\newcommand{\Q}{{\mathbb{Q}}}

\newcommand{\Z}{{\mathbb{Z}}}

\definecolor{gray85}{gray}{0.85} 
\definecolor{gray8}{gray}{0.8} 
\definecolor{gray7}{gray}{0.7} 
\definecolor{gray6}{gray}{0.6} 
\definecolor{gray5}{gray}{0.5} 
\definecolor{gray4}{gray}{0.4} 
\definecolor{gray35}{gray}{0.35} 

\definecolor{forestgreen}{rgb}{0.13, 0.55, 0.13}

\definecolor{darkgray}{rgb}{.55,.55,.55}
\definecolor{lightgray}{rgb}{.8,.8,.8}
\definecolor{verylightgray}{rgb}{1,1,1} 

\graphicspath{{Figures/}}

\NewCommandCopy{\originalvec}{\vec}
\renewcommand{\vec}[1]{{\originalvec{#1}\mkern2mu}} 

\let\Var\relax
\DeclareMathOperator{\Var}{Var}

\newif\ifshownotes
\shownotestrue
\definecolor{notecolor}{HTML}{0B6E6E}
\newcommand{\cnote}[1]{\ifshownotes{\color{notecolor}\small\sffamily\ [\textbf{Note:} #1]\ }\fi}

\shownotesfalse

\newcommand{\Fp}{\mathbb{F}_p}
\newcommand{\Pub}{\mathrm{Pub}}                     
\newcommand{\hC}{\widehat{C}}                       
\newcommand{\hphi}{\widehat{\varphi}}               
\newcommand{\tst}{t_\ast}                           
\newcommand{\Gen}{\mathsf{Gen}}
\newcommand{\Eval}{\mathsf{Eval}}
\newcommand{\cen}{\operatorname{cen}}
\newcommand{\parbit}{\operatorname{par}}           
\newcommand{\ip}[2]{\langle #1,#2\rangle}
\newcommand{\ind}[1]{[\,#1\,]}                      
\providecommand{\texorpdfstring}[2]{#1}
\title{
Quasipolynomial-size Private Simultaneous Messages,\\ Improved PIR and LDC}
        \author[1]{Marshall Ball}
	    \author[2]{Vladimir Podolskii}
        \author[2]{Morgan Prior}
        \affil[1]{New York University (\texttt{marshall@cs.nyu.edu})}
        \affil[2]{Tufts University (\texttt{podolskii.vv@gmail.com}, \texttt{morgan.prior@tufts.edu})}
\date{}

\begin{document}

\maketitle

\begin{abstract}
\normalsize
We prove that every function $f\colon\zo^n\to\zo$ admits a multiparty private simultaneous messages (PSM) protocol in which each party holds a single input bit, with communication and randomness $n^{O(\log n)}$.
Such protocols are also known as decomposable randomized encodings (DRE) or information-theoretic garbling schemes~\cite{ishai2002perfect,applebaum2017garbled}.
The previous general bound for both resources was $O(n^3 2^{n/2})$~\cite{BeimelKN18}.

The protocol splits evaluation into a function of a uniform prefix and a low-degree correction. This gives improved private information retrieval (PIR) and locally decodable codes (LDCs):
\begin{enumerate}
    \item Two-server PIR for an $N$-bit database uses $2^{O((\log\log N)^2)}$ bits of communication, improving the bound of $2^{O(\sqrt{\log N\log\log N})}$ due to Dvir and Gopi~\cite{DvirGopi16}.
    \item Three-query binary LDCs for $N$-bit messages have block length $2^{2^{O((\log\log N)^2)}}$ with constant relative distance, improving on the bound of $2^{2^{O(\sqrt{\log N\log\log N})}}$ due to Efremenko~\cite{Efremenko12}.
\end{enumerate}
The same techniques yield improvements for symmetric PIR, distributed point functions, and conditional disclosure of secrets.

\end{abstract}

\vfill
\paragraph{AI disclosure.} The main results of the paper were obtained by prompting ChatGPT 6.2 Astra. The paper itself was written iteratively, alternating between stages of LLMs writing (Chatgpt and Claude) and stages of the authors improving the presentation. In particular, the presentation of the main construction was substantially changed by the authors.

The authors verified the correctness of the results. We view the current writing as reasonably readable, but suboptimal. We intend to continue improving the presentation of the paper, and at the same time we felt that it is important to let the community know about the results as soon as we had a human-accessible version.

\newpage

\ifshownotes
\clearpage
{\color{notecolor!55!black}\sffamily\small
\setlength{\parskip}{3pt}
\subsection*{Notes for Marshall on this version \normalfont\sffamily(to hide this page and all inline notes, use \texttt{\char`\\shownotesfalse} in \texttt{main\_v2.tex})}

\textbf{9 December 2026. Applications update.}
\texttt{main\_v2.tex} updates the abstract and switches to the proof in \texttt{v2/char2.tex}.
\texttt{v2/intro.tex} links each row of Table~\ref{tab:summary} to its proof and revises the open problems.
\texttt{v2/applications.tex} adds the exact three-query binary linear code and the perfectly private three-server XOR point function, both from the same characteristic-two identity. It removes the oblivious-transfer and nine-query variants and clarifies the resource bounds for symmetric PIR. The table now cites the perfect prime-field DPF bound of~\cite[Theorem~4]{BGIK22}, and the DPF proof specifies privacy for each server's key. The evaluation proof counts recursive calls starting at every stage.
Section~\ref{sec:protocol-terminal} gives the short-input padding argument, Section~\ref{sec:app-ldc} gives the smoothness proof and the clean decoding count, and Section~\ref{sec:app-blackbox} gives the player-grouping argument.
These notes record the changes and the verification scope. The finite checks cover decoding identities, the SPIR checksum, binary LDC counts, and characteristic-two reduction steps. The asymptotic bounds use the written proofs.

\textbf{What this is.}
A new version of the whole paper: \texttt{main\_v2.tex} with one file per section in \texttt{v2/}.
It is built from the Overleaf clone of 6 December and from the applications file of the project (the earlier presentation).
The bibliography uses \texttt{mybib.bib} and \texttt{v2/refs.bib}.
The title is unchanged. I edited the abstract (the first paragraph lightly, the second one substantially); its last sentence, on AI assistance, is yours and unchanged.
Inline notes look like this: \cnote{a note}.

\textbf{How the paper is organized now.}
\begin{itemize}\setlength{\itemsep}{1pt}
\item Section~\ref{sec:intro} is new: results, a technical overview, related work, open problems.
\item Section~\ref{sec:prelim} is new: definitions, and one lookup protocol with a full proof (Lemma~\ref{lem:lookup}). It replaces the ``secret function'' lemma and the lemma on functions of low degree in the main line of the proof, and it is also the subprotocol of the symmetric-function theorem.
\item Section~\ref{sec:protocol} replaces the three ``Improved Protocol'' sections \emph{and} the subsection ``The structure of the protocol''. The structure proposition is now Theorem~\ref{thm:structure}, and its proof is the reduction phase itself: the labels, the seed and prefix, the coefficient polynomials, the referee's value and the one-stage lemma (Lemma~\ref{lem:stage}) are defined once and used for the PSM theorem, for PIR and for the running time. This is the integration you asked for.
\item Section~\ref{sec:correlation} completes the proof of the correlation lemma. Step~1 is the argument that was already in the Overleaf; Steps~2--4 and the reduction modulo $p$ are new.
\item Section~\ref{sec:app} proves the applications listed in Table~\ref{tab:summary}. Section~\ref{sec:time} is what remains of ``Running the protocol in time $2^{O(n)}$''.
\item Appendix~\ref{app:char2} proves the binary identity used for the exact three-query linear code and the XOR point function in Section~\ref{sec:app-char2}.
\end{itemize}

\textbf{Mathematical changes that you should check} (each has an inline note where it happens).
\begin{itemize}\setlength{\itemsep}{1pt}
\item The correlation lemma (Lemma~\ref{lem:correlation}) includes the cases $e=0$ and $m=0$. It guarantees the required measures over $\Fp$ for \emph{one} suitable prime $p\le2^n$.
\item Lemma~\ref{lem:flat}: the flat polynomial is the truncated product $\prod_i\varphi(X_i)$, not $\varphi(\prod_iX_i)$ modulo an ideal.
\item The residual polynomials are formal: no reduction by $\gamma^2=\gamma$ (Section~\ref{sec:protocol-residual}).
\item The parameters are explicit: $\tst=128(\lceil\log n\rceil+2)$, $R=\lceil128\ln n\rceil$, $d=\lfloor s/128\rfloor$, and the invariant $\deg C_T+2|T|\le3n$ (Lemma~\ref{lem:invariants}).
\item Corollary~\ref{cor:app-psm} states the grouping argument for players with longer inputs.
\end{itemize}

\textbf{What I checked, and how.}
I re-derived every proof in Sections~\ref{sec:prelim}--\ref{sec:time}.
In addition, a script tests the identities on small parameters with exact arithmetic (it is \texttt{verify\_dre\_paper\_v2\_identities.py} in the folder \texttt{checks/} of \texttt{PSM Lower Bounds}): the flat polynomial; the one-stage lemma with measures found by linear algebra; the explicit measure of Proposition~\ref{prop:rational-tables} for $(b,d)=(6,1)$ and $(12,2)$; the decoding identity~\eqref{eq:decoding} end to end for random functions on six bits with one stage; the ring evaluation~\eqref{eq:eval}; the counts in the proof of Theorem~\ref{thm:app-ldc}; and the lookup protocol.
The characteristic-two positional test in the local research checkout checks 775 coefficient transfers and 80 public contributions over $\mathbb F_4$. The finite checks test formulas and sign conventions. The asymptotic statements rely on the written proofs.

\textbf{What I could not verify, or verified only in part.}
\begin{itemize}\setlength{\itemsep}{1pt}
\item Prior work. What we say about the 2026 references \cite{GR26,DZ26,Lee26,AGMNO26,GMPY26,HolmgrenW26} was checked against their abstracts (for \cite{HolmgrenW26} also against the statements of the main theorems); I did not read these papers. The pointers into \cite{BCPP26} were checked against the arXiv version, the description of Efremenko's code against the ECCC version, the statements about \cite{GIKM00,BGIK22} against the papers, and those about \cite{beimel2014cryptographic} against its abstract. This check changed a few attributions (the lower bound of \cite{Lee26}, the footnotes of Table~\ref{tab:summary}); each has a note.
\item Sherstov's papers were checked in their arXiv versions only (see the note in Section~\ref{sec:correlation}); the text gives no theorem numbers, because the journal numbering may differ.
\item Whether the Overleaf has changed since the clone of 6 December (the \texttt{.git} folder of the clone was not readable from here).
\end{itemize}

\textbf{Left out on purpose} (all are in the notes folder if you want them): the conversion of the shared randomness to fair bits; the limitations of the approach (Propositions 4--6 of \texttt{whole\_monomial\_psm.pdf}); the degree-sensitive bound $2^{O(\log n\log D)}$ for functions of degree $D$ (Sections 6--7 there); the two-query codes with $N^{\varepsilon}$-bit symbols (\texttt{dre\_applications\_2026\_11\_22.tex}).

\textbf{Before circulating.}
The bibliography has duplicate entries under different keys (\texttt{Eriguchi26}/\texttt{Eriguchi2026}, \texttt{SESN23}/\texttt{shinagawa2023private}, \texttt{Ishai13}/\texttt{ishai2013randomization}); I cite one key of each pair.
}
\bigskip

\fi

{\small\tableofcontents}

\section{Introduction}\label{sec:intro}

\emph{Private simultaneous messages} (PSM) was introduced by Feige, Kilian and Naor~\cite{FKN} as a simple model of secure multiparty computation, although the name (and its extension to many parties) is due to Ishai and Kushilevitz~\cite{ishai1997private}.
In this model, $n$ players hold inputs $x_1,\dots,x_n$ and share a random string that is hidden from a referee.
Each player sends a single message to the referee, who must learn the value $f(x_1,\dots,x_n)$ of a public function $f$ and nothing else: the joint distribution of the messages may depend only on the \emph{output} value of the computation, $f(x)$.
In contrast to general secure multiparty computation: there is no interaction, privacy is information-theoretic, but honest parties start with shared randomness and only the (silent) referee is ``corrupt.''
Nonetheless, PSM is a central primitive in cryptography with a myriad of connections to other primitives. The central question is the cost of such protocols, measured in communication complexity.

We focus on the particular setting where each party's input, $x_i$, is a bit. Protocols in this setting immediately yield protocols for larger input alphabets.
Such a protocol, with one-bit inputs for each party, is also known in the literature as a perfect \emph{decomposable randomized encoding} (DRE) of $f$~\cite{IK00,ishai2002perfect,applebaum2006cryptography}, or additionally as an information-theoretic garbling scheme~\cite{yao1986generate,AC:Kolesnikov05,bellare2012foundations,applebaum2017garbled}: a randomized encoding of $x$ that reveals $f(x)$ and nothing else, and in which every block depends on a single bit of $x$.
It is also the most demanding case, since a protocol for single-bit players can be used for any other distribution of the input bits among players.

Efficient protocols are known for functions that have small formulas~\cite{AC:Kolesnikov05} or branching programs~\cite{FKN,ishai1997private,Kilian1988,ishai2002perfect}.
For an arbitrary function, however, all known protocols have communication exponential in the length of the input: $O(2^{n/2})$ for two players who hold $n$ bits each~\cite{beimel2014cryptographic}, and $O(n^3\cdot2^{n/2})$ for $n$ players who hold one bit each~\cite{BeimelKN18}; see also~\cite{assouline2021multi}.
The known lower bounds, on the other hand, are linear for two players~\cite{FKN,AHMS20} holding $n$-bit inputs, and quadratic for single-bit players~\cite{ball2020complexity,HolmgrenW26}.
No protocol with communication $2^{o(n)}$ was known for general functions.

\subsection{Our results}\label{sec:intro-results}

We show that the communication can be made quasi-polynomial.

\begin{theorem}[Main theorem]\label{thm:main}
Every function $f\colon\zo^n\to\zo$ has an $n$-party PSM protocol, in which every player holds one input bit, with perfect correctness, perfect privacy, and communication and randomness complexity $2^{O(\log^2n)}=n^{O(\log n)}$.
\end{theorem}

Equivalently, every Boolean function has a perfect decomposable randomized encoding of size $n^{O(\log n)}$.
By the remark above, the same bound holds for every number of players and every distribution of the $n$ input bits among them (Corollary~\ref{cor:app-psm}); for instance, two players who hold $n$ bits each need $2^{O(\log^2n)}$ bits of communication instead of $2^{n/2}$.
The protocol depends on $f$ in a non-uniform way, as it must, but all its parties can be implemented in time $2^{O(n)}$, which is polynomial in the size of the truth table of $f$ (Section~\ref{sec:time}).

\paragraph{The structure of the protocol.}
Our protocol, in fact, exhibits a particular structure that enables our applications to private information retrieval and locally decodable codes.
The players first individually mask their input $u=x\oplus\alpha$, where $\alpha$ is a shared random string.
The protocol messages then split into two parts.
The first part, the \emph{prefix} $\tau$, consists of $u$ and of a long list of masked products (of sensitive bits).\footnote{For example, Player 1 sends $\beta+(-1)^{u_1}\alpha_2$ where $\beta$ is a fresh random mask. In a later stage, a binary digit of \(\beta\) can play the role of \(\alpha_2\), with a fresh pad mask.}
This part is \emph{uniformly distributed} for every input, and it determines a value $a_f(\tau)$ that the referee can compute.
The second part (safely) delivers a correction $f(x)-a_f(\tau)$ which, for every fixed value $\rho$ of the shared randomness, is a polynomial of \emph{degree $O(\log n)$} in the public string $u$.
We ensure that (Theorem~\ref{thm:structure}):
\begin{equation}\label{eq:intro-decoding}
  f(x)=a_f(\tau)+\sum_{|T|=O(\log n)}c_{f,T}(\rho)\,(-1)^{\sum_{i\in T}u_i},
\end{equation}
where the coefficients $c_{f,T}(\rho)$ depend only on the shared randomness.
Moreover, both the prefix and the description of the coefficients have length $2^{O(\log^2n)}$, and $a_f$ and $c_f$ are linear in $f$.

\paragraph{Private information retrieval and locally decodable codes.}
In a two-server protocol for private information retrieval (PIR)~\cite{CGKS98}, a client retrieves a bit $f(x)$ of a database $f$ of $N=2^n$ bits that is held by two non-communicating servers, without revealing the index $x$ to either of them.
The identity~\eqref{eq:intro-decoding} immediately gives such a protocol.
The client chooses the randomness $\rho$ himself, sends the prefix $\tau$ to the first server and $\rho$ to the second, and receives $a_f(\tau)$ and the coefficients $c_f(\rho)$.
Since the client knows $u=x\oplus\alpha$, he can compute the sign $(-1)^{\sum_{i\in T}u_i}$ for each $T$.
He multiplies each coefficient returned by the second server by its sign, then adds their sum to the first server's answer $a_f(\tau)$ to recover $f(x)$.
It is not difficult to see that each of the two queries is uniformly distributed.

\begin{theorem}[Theorem~\ref{thm:app-pir}]\label{thm:intro-pir}
There is a one-round two-server PIR protocol for databases of $N$ bits with perfect correctness, perfect privacy and total communication $2^{O((\log\log N)^2)}$.
\end{theorem}

Dvir and Gopi's two-server protocol uses $2^{O(\sqrt{\log N\log\log N})}$ bits~\cite{DvirGopi16}, matching the bound from Efremenko's three-query code~\cite{Efremenko12}.
Our bound is $(\log N)^{O(\log\log N)}$: quasi-polynomial in the trivial lower bound $\log N$.

Storing each server's answers in a separate table gives a two-query locally decodable code (LDC)~\cite{KatzTrevisan00}.
Because the PIR queries are uniform, corrupting a $\delta$ fraction of entries causes decoding error at most $2\delta$.
We obtain binary answers at the cost of one extra query by adapting techniques from prior work~\cite{CGKS98,bks19}.

\begin{theorem}[Theorems~\ref{thm:app-ldc} and~\ref{thm:app-ldc2}]\label{thm:intro-ldc}
For messages of $N$ bits, there are LDCs that tolerate a constant fraction $\delta$ of corrupted symbols with the following properties:
\begin{itemize}
\item \emph{Two-query code with large alphabet.} Block length and alphabet size at most $2^{2^{O((\log\log N)^2)}}$. The decoder succeeds with probability at least $1-2\delta$.
\item \emph{Three-query binary code.} Block length at most $2^{2^{O((\log\log N)^2)}}$. The decoder succeeds with probability at least $3/4-3\delta-o(1)$.
\item \emph{Three-query linear binary code.} Block length at most $2^{2^{O((\log\log N)^3)}}$. The decoder succeeds with probability at least $1-3\delta$.
\end{itemize}
\end{theorem}
The three-query binary linear code uses the decoding identity from the alternate characteristic-two PSM construction in Appendix~\ref{app:char2}.

\paragraph{Further applications.}
The decoding identities give two-server symmetric PIR with database privacy against arbitrary simultaneous client queries, and perfectly private three-server distributed point functions over a chosen prime field and over $\F_2$.
The PSM theorem gives quasipolynomial communication and shared randomness for conditional disclosure of secrets.
For symmetric functions it gives nearly linear PSM communication via the composition of~\cite{BCPP26}.
Table~\ref{tab:summary} compares our bounds with prior work.

\begin{table}[!htbp]
\centering
\small
\setlength{\tabcolsep}{5pt}
\hypersetup{hidelinks}
\begin{tabular*}{\linewidth}{@{\extracolsep{\fill}}lll@{}}
\hline
\textbf{Result} & \textbf{Prior bound} & \textbf{This paper}\\
\hline
PSM for all functions of $n$ bits
  & $2^{O(n)}$ \cite{BeimelKN18} & $2^{O(\log^2 n)}$\\[-2pt]
{\footnotesize (total communication)} & & {\footnotesize [Theorem~\ref{thm:main-formal}]} \\[3pt]
Two-server PIR
  & $2^{O(\sqrt{\log N\log\log N})}$ \cite{DvirGopi16} & $2^{O((\log\log N)^2)}$\\[-2pt]
{\footnotesize (total communication)} & & {\footnotesize [Theorem~\ref{thm:app-pir}]} \\[3pt]
Two-query LDC
  & $2^{2^{O(\sqrt{\log N\log\log N})}}$ \cite{DvirGopi16} & $2^{2^{O((\log\log N)^2)}}$\\[-2pt]
{\footnotesize (block length and alphabet size)} & & {\footnotesize [Theorem~\ref{thm:app-ldc}(a)]} \\[3pt]
Three-query binary LDC
  & $2^{2^{O(\sqrt{\log N\log\log N})}}$ \cite{Efremenko12} & $2^{2^{O((\log\log N)^2)}}{}^{\dagger}$\\[-2pt]
{\footnotesize (block length)} & & {\footnotesize [Theorem~\ref{thm:app-ldc}(c)]} \\[3pt]
Three-query binary linear LDC
  & $2^{2^{O(\sqrt{\log N\log\log N})}}$ \cite{Efremenko12} & $2^{2^{O((\log\log N)^3)}}$\\[-2pt]
{\footnotesize (block length)} & & {\footnotesize [Theorem~\ref{thm:app-ldc2}]} \\[3pt]
Two-server SPIR
  & $O(N^{1/3})$ \cite{GIKM00} & $2^{O((\log\log N)^2)}$\\[-2pt]
{\footnotesize (communication and shared randomness)} & & {\footnotesize [Theorem~\ref{thm:app-spir}]} \\[3pt]
Three-server DPF over chosen $\Fp$
  & $O(\sqrt{N}\log p)$, perfect~\cite{BGIK22} & $2^{O((\log\log N)^2)}$, perfect\\[-2pt]
{\footnotesize (key length per server)} & & {\footnotesize [Theorem~\ref{thm:app-dpf}]} \\[3pt]
Three-server DPF over $\F_2$
  & $2^{O(\sqrt{\log N\log\log N})}$, stat.~\cite{BGIK22} & $2^{O((\log\log N)^3)}$, perfect\\[-2pt]
{\footnotesize (key length per server)} & & {\footnotesize [Theorem~\ref{thm:app-xordpf}]} \\[3pt]
CDS for $n$-bit inputs
  & $2^{O(\sqrt{n\log n})}$ \cite{LVW17} & $2^{O(\log^2 n)}$\\[-2pt]
{\footnotesize (communication and shared randomness)} & & {\footnotesize [Corollary~\ref{cor:app-cds}]} \\[3pt]
PSM for symmetric functions of $n$ bits
  & $\widetilde O(n^{3/2})$ \cite{BCPP26} & $n\cdot 2^{O((\log\log n)^2)}$\\[-2pt]
{\footnotesize (total communication)} & & {\footnotesize [Theorem~\ref{thm:app-symmetric}]} \\[3pt]
\hline
\end{tabular*}
\caption{$N$ is the database length, message length, or DPF domain size.
$^{\dagger}$On uncorrupted codewords, Efremenko's code and our binary linear code decode exactly. Our shorter binary code succeeds with probability at least $3/4-o(1)$.}
\label{tab:summary}
\end{table}
\FloatBarrier

\subsection{Proof technique}\label{sec:intro-overview}

In this section we describe the proof ideas behind our constructions.

\paragraph{Masking, and two kinds of variables.}
The players share uniform mask bits $\alpha\in\zo^n$, and player $i$ announces $u_i=x_i\oplus\alpha_i$.
The string $u$ is uniform and reveals nothing.
What remains is to let the referee learn $f(u\oplus\alpha)$: a function of the public string $u$ that depends on a secret $\alpha$ known to all players.
We work over a prime field $K=\Fp$ of odd characteristic and expand $f$ in the characters $\chi_T(u)=(-1)^{\sum_{i\in T}u_i}$:
\[
  f(x)=\sum_{T\subseteq[n]}\chi_T(u)\cdot\widehat f(T)\prod_{i\in T}(1-2\alpha_i).
\]
This is a sum of terms of the form \emph{(a character of the public string) \(\times\) (a polynomial in hidden bits)}. We call \(|T|\) the \emph{public degree} of the term and the degree of the polynomial its \emph{hidden degree}. At each reduction stage, the referee computes a value from the public messages. Subtracting this value leaves a sum of the same form with lower maximum public degree and potentially higher hidden degree. This is helpful because terms with low public degree are inexpensive in terms of communication. 

\paragraph{Low public degree is cheap.}
Suppose that all terms have public degree less than $t$.
There are fewer than $(n+1)^t$ of them, and each is a hidden multiple $c_T\cdot\chi_T(u)$ of the parity of fewer than $t$ announced bits.
A standard protocol lets the players in $T$ deliver the value $c_T\chi_T(u)+\kappa_T$ and nothing else, where the $\kappa_T$ are shared pads that sum to zero; the referee adds up what he receives.
This costs $n^{O(t)}$ bits.
For $t=n+1$, it is a trivial protocol of cost $2^{O(n)}$.
To prove Theorem~\ref{thm:main} it suffices to bring the public degree from $n$ down to $O(\log n)$ with quasi-polynomial communication.

\paragraph{Masked products.}
Let $\gamma$ be a hidden bit, for example one of the mask bits.
For every player $i$, the players share a fresh pad $\beta_i\in K$, and player $i$ sends the \emph{word}
\[
  v_i=\beta_i+(-1)^{u_i}\gamma .
\]
The words are uniform and independent of everything that was sent before, so they are harmless for privacy; the only concern is their cost.
What can the referee do with them?
Let $S\subseteq[n]$ be a set of $s$ players. We write $\zo^S$ for
the bit assignments indexed by $S$ and identify $\zo^S$ with $\zo^s$
by listing the elements of $S$ in increasing order.
Given integer weights $(\theta_i)_{i\in S}$ and a bit vector
$\sigma\in\zo^S$, the referee can form the combination
\[
  y^\sigma=\sum_{i\in S}\theta_i(-1)^{\sigma_i}v_i=z(u_S\oplus\sigma)\cdot\gamma+b^\sigma,
  \qquad z(q)=\sum_{i\in S}\theta_i(-1)^{q_i},\quad b^\sigma=\sum_{i\in S}\theta_i(-1)^{\sigma_i}\beta_i .
\]
So he holds $\gamma$, multiplied by a number that he knows, plus noise.
Moreover, flipping the sign of a word has the same effect as flipping the corresponding bit of $u$.
Hence the referee obtains such a noisy copy of $\gamma$ for \emph{every} point $q=u_S\oplus\sigma$ of the cube $\zo^S$, and the noise $b^\sigma$, although unknown to him, does not depend on $u$.

\paragraph{Removing a term with one hidden bit.}
Suppose that we want to get rid of the term $\chi_S(u)\cdot\gamma$.
Let $\varphi$ be a univariate polynomial of degree $D$ that is \emph{flat} at $0$ and at $1$: $\varphi(c+Z)=c+\sum_{k>d}g_k(c)Z^k$ for $c\in\zo$.
For its homogenization $G(z,y)=z^D\varphi(y/z)$ this means that $G(z,z\gamma+b)=z^D\gamma+\sum_{k>d}g_k(\gamma)\,b^kz^{D-k}$.
Let $\mu\colon\zo^S\to K$ be a \emph{measure} on the cube, and write $\mu(q)$ for the \emph{weight} it assigns to $q$.
Its correlation with a function $h\colon\zo^S\to K$ is $\sum_{q\in\zo^S}\mu(q)h(q)$.
The referee computes
\[
  \Pub=\chi_S(u)\sum_{\sigma\in\zo^S}\mu(u_S\oplus\sigma)\cdot G\bigl(z(u_S\oplus\sigma),\,y^\sigma\bigr).
\]
Expanding $G$ gives
\begin{equation}\label{eq:intro-pub}
\begin{split}
  \Pub={}&\chi_S(u)\,\gamma\cdot\sum_{q}\mu(q)z(q)^D\\
  &+\sum_{k>d}g_k(\gamma)\cdot\chi_S(u)\sum_{\sigma}(b^\sigma)^k\,\mu(u_S\oplus\sigma)\,z(u_S\oplus\sigma)^{D-k}.
\end{split}
\end{equation}
If $\sum_q\mu(q)z(q)^D=1$, the first term is the term that we want to remove.
The $k$th error term is $\chi_S(u)$ times a \emph{convolution} over the cube of the function $\sigma\mapsto(b^\sigma)^k$, about which we know nothing, with the function $\psi_k(q)=\mu(q)z(q)^{D-k}$, which we control.
A convolution has a Fourier coefficient at a set $A$ only if both factors do.
So if $\psi_k$ has no Fourier coefficients on sets of size at most $d$, neither has the convolution; and multiplication by $\chi_S$ maps $\chi_A$ to $\chi_{S\setminus A}$.
The error then consists of hidden multiples of characters of public degree less than $s-d$.
In other words,
\[
  \chi_S(u)\cdot\gamma=\Pub-(\text{terms of public degree less than }s-d),
\]
where the hidden parts of the new terms are polynomials in $\gamma$ and in the pads.
Since $k>d$ in~\eqref{eq:intro-pub}, the measure $\mu$ must satisfy
\begin{equation}\label{eq:intro-correlations}
  \sum_q\mu(q)\,z(q)^D=1
  \qquad\text{and}\qquad
  \sum_q\mu(q)\,Q(q)\,z(q)^e=0
\end{equation}
for all functions $Q$ of degree at most $d$ on the cube and all $0\le e<D-d$. The correlation lemma (Lemma~\ref{lem:correlation}) discussed below gives a choice of $z$ and $\mu$ satisfying these identities.

\paragraph{Many hidden bits.}
In general a term carries a product $\gamma_1\cdots\gamma_m$ of hidden bits.
We replace $\varphi$ by a polynomial $P_m$ in $m$ variables that agrees with the product on $\zo^m$ and is flat to order $d$ at every Boolean point (Lemma~\ref{lem:flat}), and the referee evaluates its homogenization at the noisy copies of $\gamma_1,\dots,\gamma_m$.
This is why we need one word for every player and every hidden bit, but not more: the same words serve all terms.
The crucial point is that flatness is cheap: $P_m$ can be chosen of degree $m+2d$.
The new terms therefore have public degree less than $|S|-d$ and hidden degree at most $m+2d$, in the old hidden bits and the binary digits of the new pads.
One stage trades $d$ units of public degree for $2d$ units of hidden degree, so the hidden degree never exceeds $3n$.

\paragraph{The correlation problem.}\label{par:intro-correlation-problem}
The problem is to find a linear form $z$ and a measure $\mu$ whose correlation with $z^D$ is $1$ and whose correlation with every product $Qz^e$ in~\eqref{eq:intro-correlations} is $0$. We need this when $d$ is a constant fraction of $s$, while $D=m+2d$ can be as large as $3n$ and $s$ as small as $O(\log n)$.


Denote $c_0=\sum_{i=1}^s\theta_i$, so that
$z(q)=c_0-2\sum_{i=1}^s\theta_i q_i$.
We choose the weights $\theta_i$ so that, for each $r=0,\ldots,D$,
the level set $\{q:z(q)=c_0-2r\}$ supports signed weights $\nu_r(q)$
that sum to one. Their key property is that, for every polynomial $Q$
of degree at most $d$, the correlation
\[
  P_Q(r)=\sum_{q\in\{0,1\}^s}\nu_r(q)Q(q)
\]
is a polynomial in $r$ of degree at most $d$.
Since $z(q)=c_0-2r$ wherever $\nu_r(q)\ne0$, the correlation with
$Qz^e$ is $(c_0-2r)^e P_Q(r)$. For $e<D-d$, this has degree less
than $D$, so its $D$th finite difference vanishes. The correlation
with $z^D$, on the other hand, is $(c_0-2r)^D$, whose $D$th finite
difference is $(-2)^D D!$. Taking the same finite difference of the
weights $\nu_r$ and dividing by $(-2)^D D!$ therefore gives the
desired correlation weights $\mu$.

We obtain these level sets $\{q:z(q)=c_0-2r\}$ by adapting a construction of
Sherstov~\cite{Sherstov13,Sherstov21}. Write $s=2b$ and split the
coordinates into two strings $X,Y\in\zo^b$. We use an integer modulus
$M>D$ and weights $\omega_1,\ldots,\omega_b\in\{0,\ldots,M-1\}$.
For each residue $r\in\{0,\ldots,M-1\}$, the fiber over $r$ is
\[
  F_r=\left\{X\in\zo^b:\omega\cdot X\equiv r\pmod M\right\},
  \qquad \omega\cdot X=\sum_{i=1}^b\omega_i X_i.
\]
We choose $\omega$ so that each fiber supports signed rational weights
whose correlation with every polynomial $Q\colon\zo^b\to\Q$ of
degree at most $d$ equals the average of $Q$ over $\zo^b$.

For $X\in F_r$, the quotient $(\omega\cdot X-r)/M$ is an integer
in $\{0,\ldots,b-1\}$. We spread the weight of $X$ uniformly over
all $Y\in\zo^b$ whose Hamming weight equals this quotient. Taking
the coefficients of $z$ to be $\omega_1,\ldots,\omega_b$ on the
first $b$ coordinates and $-M$ on the last $b$ coordinates gives
\[
  z(X,Y)=z(0)-2\bigl(\omega\cdot X-M|Y|\bigr)=z(0)-2r
\]
for every such pair. We use the level sets with $r=0,\ldots,D$
in the finite difference.

\paragraph{Iterating.}
We apply this step to all terms of large public degree at once, with $S$ essentially the whole set $T$ and $d=\lfloor|S|/128\rfloor$.
Each stage reduces the largest public degree by a constant factor, so $O(\log n)$ stages bring it down to $O(\log n)$.
Each stage sends one word for every player and every hidden bit in existence, and the binary digits of the new pads become hidden bits of the next stage.
Thus the number of hidden bits, and of words, is multiplied by $n^{O(1)}$ per stage, which gives $n^{O(\log n)}$ in total, and the terminal phase costs $n^{O(\log n)}$ as well.
Privacy is immediate: the words are uniform, and the terminal messages are determined by their sum up to uniform pads.

\paragraph{From PSM to PIR.}
The words of all stages, together with $u$, form the prefix $\tau$ of~\eqref{eq:intro-decoding}; the referee's values $\Pub$ add up to $a_f(\tau)$, and the hidden parts of the remaining terms are the coefficients $c_{f,T}(\rho)$.
For fixed $x$, the map from the shared randomness $\rho$ to the prefix is a bijection, because every word is a fresh pad plus something already determined.
So a PIR client can send $\tau$ to one server and $\rho$ to the other.
It is curious that the roles are reversed: in PSM the function is public and the input is hidden from the referee, whereas in PIR the function is the database and the index is hidden from the servers.
Earlier work derived PSM protocols from PIR protocols~\cite{beimel2014cryptographic}; here the implication goes the other way.

\paragraph{Characteristic two.}
The characteristic-two reduction uses masked words indexed by blocks of $O(\log n)$ coordinates. Appendix~\ref{app:char2} proves the resulting binary decoding identity used in Section~\ref{sec:app-char2}.

\subsection{Related work}\label{sec:intro-related}

\paragraph{PSM protocols and randomized encodings.}
The PSM model was introduced in~\cite{FKN,ishai1997private}, and randomized encodings in~\cite{IK00,ishai2002perfect,applebaum2006cryptography}; see the surveys~\cite{ishai2013randomization,applebaum2017garbled}.
For general functions, the two-party protocol of~\cite{FKN} has communication $O(2^n)$ for inputs of $n$ bits; this was improved to $O(2^{n/2})$ in~\cite{beimel2014cryptographic} and extended to more players in~\cite{BeimelKN18,assouline2021multi}.
Lower bounds for two players are $3n-O(\log n)$~\cite{FKN,AHMS20}.
For players who hold one bit each, Ball et al.~\cite{ball2020complexity} proved lower bounds of $\Omega(n^2/\log n)$ for explicit functions, and Holmgren and Wu~\cite{HolmgrenW26} a bound of $\Omega(n^2)$ for a non-explicit function; a bound that grows with both the number of players and the input length is given in~\cite{DBLP:conf/citc/BallR22}.
Thus the gap between the upper and the lower bounds is now between quadratic and quasi-polynomial.
PSM protocols for symmetric functions were studied in~\cite{SESN23,EriguchiShinagawa2025,Eriguchi26,BCPP26}, and upper bounds in terms of the Fourier $\ell_1$-norm of $f$ were recently obtained in~\cite{GMPY26}.

\paragraph{Conditional disclosure of secrets.}
CDS was introduced in~\cite{GIKM00} and is a weaker primitive than PSM.
Liu, Vaikuntanathan and Wee~\cite{LVW17} showed that it has communication $2^{O(\sqrt{n\log n})}$ for every predicate, so this weaker primitive does not require exponential communication; their protocols build on the techniques behind the PIR protocols of~\cite{DvirGopi16}.
The multiparty version~\cite{LVW18} led to the first secret-sharing schemes for general access structures with share size $2^{cn}$, $c<1$; see~\cite{ApplebaumNir21} for later improvements.
CDS protocols also give secret-sharing schemes for forbidden-graph and uniform access structures~\cite{beimel2014cryptographic,BeimelKN18}; we do not work out the consequences of Corollary~\ref{cor:app-cds} for secret sharing.

\paragraph{Private information retrieval and locally decodable codes.}
PIR was introduced by Chor et al.~\cite{CGKS98}, who gave a two-server protocol with communication $O(N^{1/3})$, and locally decodable codes by Katz and Trevisan~\cite{KatzTrevisan00}.
Protocols with sub-polynomial communication were obtained by Yekhanin~\cite{Yekhanin08} and Efremenko~\cite{Efremenko12} for three servers and by Dvir and Gopi~\cite{DvirGopi16} for two; see~\cite{GKS25} and, under a number-theoretic conjecture,~\cite{GR26} for recent improvements for larger numbers of servers.
To our knowledge all these constructions are based on matching-vector families, and their communication is $2^{(\log N)^{\Omega(1)}}$.
Our protocol is of a different nature.
On the negative side, two-server PIR requires $(6-o(1))\log N$ bits of communication~\cite{Lee26}, which improves the constant~$5$ of~\cite{WdW05}; binary two-query codes have exponential length~\cite{KdW04} (see~\cite{GKST06} for linear codes); and binary three-query codes have length $\tilde\Omega(N^3)$~\cite{AGKM23}.

\paragraph{Linear forms for the correlation problem.}
The linear forms $z$ used in the \hyperref[par:intro-correlation-problem]{correlation problem in Section~\ref*{sec:intro-overview}} come from Sherstov's work on the threshold degree of the intersection of two halfspaces~\cite{Sherstov13}, where a random subset sum modulo a power of two is used to construct a halfspace whose level sets support probability distributions that polynomials of low degree cannot tell apart; an explicit construction of such halfspaces is given in~\cite{Sherstov21}.
We need less than what is proved there, since signed measures suffice for us, and we give a short self-contained proof.

\subsection{Open problems}\label{sec:intro-open}

\begin{itemize}
\item \emph{Polynomial size.} Does every function have a PSM protocol with communication $n^{O(1)}$? Within our approach both the number of masked products and the number of terms of the low-degree remainder are $n^{\Theta(\log n)}$ (Remark~\ref{rem:bound}), so new ideas are needed even for $n^{o(\log n)}$. The best lower bounds are quadratic.
\item \emph{PIR and codes.} Is there a two-server PIR protocol with communication $(\log N)^{O(1)}$, or a locally decodable code with a constant number of queries and polynomial length? Can the number of servers or queries be used to improve our bounds?
\item \emph{Perfect completeness and linearity.} Can the cubic exponent for exact three-query binary linear codes and three-server XOR point functions be reduced to the square exponent of the odd-prime construction? Can the XOR point function be evaluated in time polynomial in the key length and $\log N$?
\item \emph{Efficiency.} Our encoder runs in time $2^{O(n)}$ for every function. For which functions can it be made to run in time polynomial in the size of the encoding? A positive answer for all functions with small circuits would give information-theoretic garbling of circuits with quasi-polynomial overhead.
\end{itemize}

\paragraph{Organization.}
Section~\ref{sec:prelim} contains the definitions and a standard protocol for private table lookup.
Section~\ref{sec:protocol} describes the protocol and proves Theorem~\ref{thm:main} and the structure theorem, using the correlation lemma, which we prove in Section~\ref{sec:correlation}.
Section~\ref{sec:app} contains the applications, and Section~\ref{sec:time} shows that the protocol can be run in time $2^{O(n)}$.
Appendix~\ref{app:char2} proves the characteristic-two decoding identity.

\section{Preliminaries}\label{sec:prelim}

\paragraph{Notation.}
We write $[n]=\{1,\dots,n\}$, and all logarithms are to base~$2$ unless stated otherwise ($\ln$ is the natural logarithm).

For a finite set $S$, we write $\zo^S$ for the set of bit assignments
indexed by $S$ (or in other words, for the set of functions from $S$ to $\zo$). If $S=\{i_1<\cdots<i_s\}\subseteq[n]$, we identify
each $q\in\zo^S$ with the string $(q_{i_1},\ldots,q_{i_s})\in\zo^s$.
For $x\in\zo^n$, we write $x_S=(x_i)_{i\in S}$ for its restriction
to $S$, $|x|$ for its Hamming weight, and $\oplus$ for bitwise XOR.

For a statement $\mathcal{E}$, the bracket $\ind{\mathcal{E}}$ is $1$ if $\mathcal{E}$ holds and $0$ otherwise.

For a map $g\colon A\to B$ and a value $r\in B$, the \emph{fiber}
of $g$ over $r$ is the set $\{x\in A:g(x)=r\}$. For a scalar-valued
function, we also call this set the \emph{level set} at $r$ and
abbreviate it as $\{g=r\}$. In Section~\ref{sec:correlation}, we use
\emph{fiber} for the inputs giving a specified subset sum modulo $M$,
and \emph{level set} for the inputs giving a specified integer value
of the linear form $z$.

Throughout the paper $K=\Fp$ is a prime field of \emph{odd} characteristic and $w=\lceil\log p\rceil$ is the number of bits of a field element.
The bits $0,1$ are also elements of $K$.
When we speak of the binary digits of $\beta\in K$ we identify $\beta$ with its representative in $\{0,\dots,p-1\}$ and write $\beta[0],\dots,\beta[w-1]\in\zo$ for the digits, so that
\begin{equation}\label{eq:digits}
  \beta=\sum_{\delta=0}^{w-1}2^{\delta}\,\beta[\delta]\qquad\text{in }K .
\end{equation}

\paragraph{Characters.}
For $T\subseteq[n]$ the \emph{character} $\chi_T\colon\zo^n\to\{1,-1\}\subseteq K$ is
\[
  \chi_T(u)=(-1)^{\sum_{i\in T}u_i}=\prod_{i\in T}(1-2u_i).
\]
We have $\chi_T(u\oplus u')=\chi_T(u)\chi_T(u')$, $\chi_T\chi_{T'}=\chi_{T\triangle T'}$, and $\sum_{u\in\zo^n}\chi_T(u)=2^n\ind{T=\emptyset}$.
Since $2$ is invertible in $K$, every function $g\colon\zo^n\to K$ has a unique \emph{Fourier expansion}
\[
  g=\sum_{T\subseteq[n]}\widehat g(T)\,\chi_T,
  \qquad
  \widehat g(T)=2^{-n}\sum_{u\in\zo^n}g(u)\chi_T(u)\in K .
\]
The \emph{degree} of $g$ is the largest $|T|$ with $\widehat g(T)\ne0$.
It equals the degree of the multilinear polynomial that represents $g$, because $\chi_{\{i\}}(u)=1-2u_i$ and $u_i=(1-\chi_{\{i\}}(u))/2$.
We will use the following consequence of multiplicativity: for $\sigma\in\zo^n$, the Fourier coefficients of the shifted function $u\mapsto g(u\oplus\sigma)$ are $\chi_T(\sigma)\widehat g(T)$.
In particular, a shift does not change the set of $T$ with a nonzero coefficient.

\subsection{Private simultaneous messages}\label{sec:prelim-psm}

\begin{definition}[PSM protocol \cite{FKN,ishai1997private}]
Let $\mathcal{X}_1,\dots,\mathcal{X}_k$ and $\mathcal{Z}$ be finite sets and let $f\colon\mathcal{X}_1\times\dots\times\mathcal{X}_k\to\mathcal{Z}$.
A $k$-party \emph{private simultaneous messages} (PSM) protocol for $f$ consists of a finite set $\mathcal{R}$ of random strings, of \emph{encoders} $M_i\colon\mathcal{X}_i\times\mathcal{R}\to\zo^{c_i}$ for $i\in[k]$, and of a \emph{decoder} $\Dec\colon\zo^{c_1}\times\dots\times\zo^{c_k}\to\mathcal{Z}$.
We write $M(x,r)=(M_1(x_1,r),\dots,M_k(x_k,r))$ for the \emph{transcript}.
The protocol is
\begin{itemize}
\item \emph{perfectly correct} if $\Dec(M(x,r))=f(x)$ for all inputs $x$ and all $r\in\mathcal{R}$, and
\item \emph{perfectly private} if there is a randomized algorithm $\Sim$ such that, for every input $x$, the output of $\Sim(f(x))$ has the same distribution as $M(x,r)$ for a uniformly distributed $r\in\mathcal{R}$.
\end{itemize}
The \emph{communication complexity} of the protocol is $c_1+\dots+c_k$ and its \emph{randomness complexity} is $\lceil\log|\mathcal{R}|\rceil$.
\end{definition}

We think of $k$ players who share $r$; player $i$ holds $x_i$ and sends $M_i(x_i,r)$ to a referee who does not know $r$.
Privacy says that the distribution of the transcript depends on the input only through the value $f(x)$.
All protocols in this paper are perfectly correct and perfectly private, and we usually omit these adjectives.
We allow $\mathcal{R}$ to be any finite set; in our protocols a random string consists of bits and of uniform elements of $\Fp$.

\paragraph{Single-bit players and randomized encodings.}
Our main object is the case $k=n$ and $\mathcal{X}_i=\zo$, in which every player holds one bit.
Such a protocol is the same thing as a (perfect) \emph{decomposable randomized encoding} of $f$ \cite{IK00,ishai2002perfect,applebaum2006cryptography}: the randomized map $x\mapsto M(x,r)$ encodes $f(x)$ and nothing else, and each of its $n$ blocks depends on a single bit of $x$.
It is the hardest case: if the $n$ input bits are distributed among fewer players in any way, each player can play the roles of the single-bit players that hold her bits.
Hence a PSM protocol for single-bit players gives a protocol with the same communication and randomness for every partition of the input.

\subsection{Delivering one entry of a secret table}\label{sec:prelim-lookup}

The following standard protocol is our only tool for delivering information that depends on several inputs at once.
A group of players knows a table $b$ that the referee must not learn, each of them holds a group element, and the referee should learn the entry of the table at the sum of these elements.
We use the version from~\cite[proof of Theorem~36]{BCPP26}; similar protocols go back to~\cite{Kilian1988,FKN,ishai1997private}.

\begin{lemma}[Private lookup]\label{lem:lookup}
Let $A$ and $V$ be finite abelian groups and let $k\ge1$.
Suppose that $k$ players share a table $b\colon A\to V$ and fresh uniform randomness, and that player $i$ holds $y_i\in A$.
There is a protocol in which every player sends one message that depends on $y_i$, on $b$ and on the fresh randomness, with the following properties.
\begin{enumerate}[label=\textup{(\alph*)}]
\item The referee can compute $b(y_1+\dots+y_k)$ from the messages.
\item There is a randomized algorithm $\Sim$ such that for every table $b$ and all $y_1,\dots,y_k$, the joint distribution of the messages is that of $\Sim\bigl(b(y_1+\dots+y_k)\bigr)$.
\item The total length of the messages is $k\lceil\log|A|\rceil+\bigl((k-1)|A|+1\bigr)\lceil\log|V|\rceil$ bits, and the fresh randomness consists of $k$ uniform elements of $A$ and $(k-1)|A|$ uniform elements of $V$.
\end{enumerate}
\end{lemma}

Property (b) holds for every fixed table.
Hence the messages reveal nothing but the entry $b(y_1+\dots+y_k)$, even if $b$ is correlated with other information that the referee has.

\begin{proof}
The players share uniform $a_1,\dots,a_k\in A$ and uniform tables $R_1,\dots,R_{k-1}\colon A\to V$, and they define one more table by $R_k(z)=b(z-a_1-\dots-a_k)$.
Player $i$ sends $c_i=y_i+a_i$.
In addition, player~$1$ sends the entry $R_1(c_1)\in V$, and every player $i\ge2$ sends the whole table
\[
  Q_i(z)=R_i(z)-R_{i-1}(z-c_i),\qquad z\in A .
\]
This gives the lengths in (c).

\emph{Correctness.}
Let $s_i=c_1+\dots+c_i$.
Then $Q_i(s_i)=R_i(s_i)-R_{i-1}(s_{i-1})$, so the sum $R_1(s_1)+\sum_{i=2}^kQ_i(s_i)$ telescopes to $R_k(s_k)=b(s_k-a_1-\dots-a_k)=b(y_1+\dots+y_k)$.

\emph{Privacy.}
Fix $b$ and $y_1,\dots,y_k$.
The vector $(c_1,\dots,c_k)$ is uniform in $A^k$.
Condition on its value, that is, on $a_1,\dots,a_k$; then $R_k$ is a fixed table.
The map $(R_1,\dots,R_{k-1})\mapsto(Q_2,\dots,Q_k)$ is a bijection: from $Q_k$ and $R_k$ we recover $R_{k-1}(z)=R_k(z+c_k)-Q_k(z+c_k)$, then $R_{k-2}$ from $Q_{k-1}$ and $R_{k-1}$, and so on.
Hence $(Q_2,\dots,Q_k)$ is uniform and independent of $(c_1,\dots,c_k)$.
Finally, by the correctness computation, the remaining entry is determined by the other messages and by the delivered value $v=b(y_1+\dots+y_k)$, namely $R_1(c_1)=v-\sum_{i\ge2}Q_i(s_i)$.
So $\Sim(v)$ samples $c_1,\dots,c_k$ and $Q_2,\dots,Q_k$ uniformly and outputs them together with this entry.
\end{proof}

\section{The protocol}\label{sec:protocol}

In this section we describe the protocol and prove Theorem~\ref{thm:main}.
The protocol has two phases.
In the \emph{reduction phase} the players send masked inputs and many masked products; these messages are uniformly distributed, and they allow the referee to compute a value $a_f$ that differs from $f(x)$ by a function of low degree in the masked inputs.
In the \emph{terminal phase} the players deliver this low-degree remainder.
The reduction phase is where the work is done, and its output, Theorem~\ref{thm:structure}, is also the starting point of our applications to private information retrieval.

The proof uses two algebraic tools.
The first, Lemma~\ref{lem:flat}, is an elementary fact about polynomials and is proved here.
The second, the correlation lemma (Lemma~\ref{lem:correlation}), is stated in Section~\ref{sec:protocol-params} and proved in Section~\ref{sec:correlation}.

\subsection{Parameters}\label{sec:protocol-params}

Fix the number $n$ of players.
Every function on $n\le 15$ bits has a PSM protocol of constant size, so we assume $n\ge16$ throughout.
We use the following parameters; no attempt was made to optimize the constants.
\begin{itemize}
\item The \emph{threshold} $\tst=128\,(\lceil\log n\rceil+2)$. Sets $T\subseteq[n]$ with $|T|\ge\tst$ are called \emph{large}, and
\[
  \cT=\{T\subseteq[n]:|T|<\tst\}
\]
is the family of small sets. Note that $|\cT|\le(n+1)^{\tst}$.
\item The number of \emph{stages} $R=\lceil128\ln n\rceil$.
\item An even integer $s$ with $\tst\le s\le n$ is called \emph{admissible}, and for such $s$ we put $d=d(s)=\lfloor s/128\rfloor$.
Thus $d\ge\lceil\log n\rceil+2$, and hence
\begin{equation}\label{eq:admissible}
  3n+2d<4n\le 2^{d+1}\qquad\text{for every admissible }s.
\end{equation}
\end{itemize}
If $\tst>n$ there are no large sets and no admissible $s$; then the reduction phase below is void and the protocol consists of the terminal phase only.
(This is the case for $n<1664$; the protocol is of interest for larger $n$.)

The correlation lemma below provides the field, linear forms and measures used by the protocol.
For integers $\theta_1,\dots,\theta_s$ we consider the linear form
\begin{equation}\label{eq:z}
  z(q)=\sum_{\ell=1}^{s}\theta_\ell\,(-1)^{q_\ell},\qquad q\in\zo^s,
\end{equation}
and we regard its values as elements of $K = \mathbb{F}_p$ for some prime $p$.

\begin{lemma}[Correlation lemma]\label{lem:correlation}
For every $n\ge16$ there are a prime $p$ with $4n<p\le2^n$ and, for every admissible $s$, integers $\theta_1,\dots,\theta_s$ (depending on $s$) with the following property.
Let $K=\Fp$, let $z=z_s$ be the form~\eqref{eq:z}, and let $d=d(s)$.
For every integer $m$ with $0\le m\le3n$ there is a measure $\mu=\mu_{s,m}\colon\zo^s\to K$ such that, with $D=m+2d$,
\begin{align}
  \sum_{q\in\zo^s}\mu(q)\,z(q)^{D}&=1, \label{eq:M1}\\
  \sum_{q\in\zo^s}\mu(q)\,Q(q)\,z(q)^{e}&=0 \label{eq:M2}
\end{align}
for every function $Q\colon\zo^s\to K$ of degree at most $d$ and every integer $e$ with $0\le e\le D-d-1$.
\end{lemma}

Thus $\mu$ has correlation $1$ with $z^D$ and correlation $0$ with
every product $Qz^e$ in~\eqref{eq:M2}.
We fix $p$, the coefficients $\theta^{(s)}$ of the linear forms and the measures $\mu_{s,m}$ once and for all. They depend only on $n$ and are known to everybody.

\subsection{Seeds, labels and words}\label{sec:protocol-words}

Player $i$ holds $x_i\in\zo$.
The players share uniform \emph{mask bits} $\alpha=(\alpha_1,\dots,\alpha_n)\in\zo^n$, and player $i$ sends
\[
  u_i=x_i\oplus\alpha_i .
\]
The string $u=x\oplus\alpha$ is uniformly distributed, so it tells the referee nothing about $x$.

The remaining messages of the reduction phase are organized in $R$ stages.
(All messages of the protocol are sent simultaneously; the stages only organize the description.)
A \emph{label} is a name for one bit of the shared randomness, and for a label $\gamma$ we write $\gamma(\rho)\in\zo$ for the value of this bit when the shared randomness is $\rho$.
Stage $j\in\{0,\dots,R-1\}$ works with a set $\Lambda_j$ of labels.
Initially
\[
  \Lambda_0=\{\alpha_1,\dots,\alpha_n\}.
\]
In stage $j$, for every player $i\in[n]$ and every label $\gamma\in\Lambda_j$, the players share a fresh uniform \emph{pad} $\beta_{i,\gamma}\in K$, and player $i$ sends the \emph{word}
\begin{equation}\label{eq:words}
  v_{i,\gamma}=\beta_{i,\gamma}+(-1)^{u_i}\,\gamma(\rho)\ \in K .
\end{equation}
Thus $v_{i,\gamma}=\beta_{i,\gamma}$ if $\gamma(\rho)=0$ and $v_{i,\gamma}=\beta_{i,\gamma}\pm1$ otherwise, where the sign is the character $\chi_{\{i\}}(u)$ of the bit that player $i$ has announced.
The binary digits of the new pads become labels of the next stage:
\[
  \Lambda_{j+1}=\Lambda_j\cup\bigl\{\beta_{i,\gamma}[\delta]:i\in[n],\ \gamma\in\Lambda_j,\ 0\le\delta<w\bigr\}.
\]
The pads and words are chosen afresh in every stage, and we suppress the stage in the notation.
Since $|\Lambda_{j+1}|=(1+nw)|\Lambda_j|$, we have $|\Lambda_j|=n(1+nw)^j$.
Let
\[
  L=n\sum_{j=0}^{R-1}|\Lambda_j|
\]
be the total number of words.
We call
\[
  \rho=(\alpha,\beta)\in\Omega:=\zo^n\times K^{L}
  \qquad\text{and}\qquad
  \tau(x,\rho):=(u,v)\in\Omega
\]
the \emph{seed} and the \emph{prefix}; here $\beta\in K^L$ is the vector of all pads and $v\in K^L$ is the vector of all words~\eqref{eq:words}.
The prefix is the transcript of the reduction phase.
Its length is
\begin{equation}\label{eq:prefix-length}
  n+Lw=n\,(1+nw)^R\ \text{ bits}.
\end{equation}

\begin{lemma}[The prefix is uniform]\label{lem:bijection}
For every fixed $x\in\zo^n$, the map $\rho\mapsto\tau(x,\rho)$ is a bijection of\/ $\Omega$.
In particular, if the seed is uniform in $\Omega$ then so is the prefix, whatever the input is.
\end{lemma}

\begin{proof}
From $\tau=(u,v)$ we recover $\alpha=u\oplus x$, and then all pads stage by stage as $\beta_{i,\gamma}=v_{i,\gamma}-(-1)^{u_i}\gamma(\rho)$: a label $\gamma\in\Lambda_j$ is a mask bit or a digit of a pad of an earlier stage, so $\gamma(\rho)$ is already known.
Hence the map is injective, and it maps the finite set $\Omega$ to itself.
\end{proof}

Table~\ref{tab:knowledge} summarizes who knows what.
The point of the words is that the referee learns the hidden bit $\gamma(\rho)$ ``up to a pad'', multiplied by a sign that he knows; the pad is in turn a combination of hidden bits, to which the same treatment is applied in the next stage.

\begin{table}[ht]
\centering
\small
\renewcommand{\arraystretch}{1.25}
\begin{tabular}{@{}lll@{}}
\hline
Object & Known to the players & Known to the referee\\
\hline
input bit $x_i$ & player $i$ only & no\\
seed $\rho=(\alpha,\beta)$: masks and pads, hence all $\gamma(\rho)$ & all players & no\\
prefix $\tau=(u,v)$: masked inputs and words & player $i$: only $u_i$, $v_{i,\gamma}$ & yes\\
$f$, the field $K$, the coefficients $\theta$, the measures $\mu_{s,m}$ & all players & yes\\
\hline
\end{tabular}
\caption{Who knows what in the reduction phase. A quantity that depends only on the seed (and on $f$) can be computed by every player; a quantity that depends only on the prefix can be computed by the referee.}
\label{tab:knowledge}
\end{table}

\subsection{The residual and the two degrees}\label{sec:protocol-residual}

Let $f\colon\zo^n\to K$; the case of interest is a Boolean function, with values $0,1\in K$.
Expanding $f$ in characters and using $x=u\oplus\alpha$ we get
\begin{equation}\label{eq:initial}
  f(x)=\sum_{T\subseteq[n]}\widehat f(T)\,\chi_T(u)\,\chi_T(\alpha)
      =\sum_{T\subseteq[n]}\chi_T(u)\cdot\widehat f(T)\prod_{i\in T}(1-2\alpha_i).
\end{equation}
This is a sum of terms of the form
\begin{equation}\label{eq:term}
  \text{(a character of the public string $u$)}\ \times\ \text{(a polynomial in hidden bits)} ,
\end{equation}
and all intermediate objects of the protocol have this form.
To handle them we introduce one variable $X_\gamma$ for every label~$\gamma$.
For a polynomial $C$ in the variables $X_\gamma$, $\gamma\in\Lambda_j$, with coefficients in $K$, and for a seed $\rho$, we write
\[
  C(\rho)\in K
\]
for the value of $C$ at $X_\gamma=\gamma(\rho)$.
We treat these polynomials as formal polynomials: we do \emph{not} reduce them using $X_\gamma^2=X_\gamma$, and a monomial may contain a variable several times.
This costs nothing, because all we use about the labels is that their values are Boolean, and it will be convenient in Section~\ref{sec:time}.
\cnote{The Overleaf draft simplifies monomials using $\gamma^2=\gamma$. Not doing so changes none of the bounds, removes the need to argue about ``combining like terms'', and is what makes the $2^{O(n)}$-time evaluation of Section~\ref{sec:time} work.}

\begin{definition}[Residual]
A \emph{residual} at stage $j$ is a family $C=(C_T)_{T\subseteq[n]}$ of polynomials $C_T\in K[X_\gamma:\gamma\in\Lambda_j]$.
It represents the function $(u,\rho)\mapsto\sum_{T}\chi_T(u)\,C_T(\rho)$.
The \emph{public degree} of the term $\chi_T(u)C_T(\rho)$ is $|T|$, and its \emph{hidden degree} is $\deg C_T$.
\end{definition}

By~\eqref{eq:initial}, the function $f$ is represented by the \emph{initial residual}
\begin{equation}\label{eq:C0}
  C^{(0)}_T=\widehat f(T)\prod_{i\in T}\bigl(1-2X_{\alpha_i}\bigr),\qquad T\subseteq[n],
\end{equation}
whose terms have public degree and hidden degree $|T|\le n$.
The reduction phase maintains, for $j=0,1,\dots,R$, a residual $C^{(j)}$ at stage $j$ and a function $a^{(j)}\colon\Omega\to K$ such that
\begin{equation}\label{eq:invariant}
  f(x)=a^{(j)}\bigl(\tau(x,\rho)\bigr)+\sum_{T\subseteq[n]}\chi_T(u)\,C^{(j)}_T(\rho)
  \qquad\text{for all $x\in\zo^n$ and $\rho\in\Omega$}.
\end{equation}
The value $a^{(j)}(\tau)$ is what the referee has computed from the prefix after $j$ stages; initially $a^{(0)}=0$.
The players know the seed, so they know the coefficients $C^{(j)}_T(\rho)$; the referee knows $u$, so he knows the characters.

\paragraph{Why low public degree is good.}
Suppose that all terms of a residual have public degree less than $t$.
There are at most $(n+1)^{t}$ such terms, and each is a secret multiple of the parity of fewer than $t$ public bits, which can be delivered by Lemma~\ref{lem:lookup} at a cost of $O(tw)$ bits.
So the remainder can be delivered with $n^{O(t)}$ bits.
(With $t=n+1$ this is a trivial protocol of cost $2^{O(n)}$ for every function.)
The goal of the reduction phase is therefore to bring the public degree from $n$ down to $\tst=O(\log n)$.
In each stage we will replace every term of large public degree $t$ by a value that the referee can compute and by new terms of public degree at most $(1-\frac1{128})t+1$, while the hidden degree grows only by an additive $O(t)$.

\subsection{First tool: a flat extension of the product}\label{sec:protocol-flat}

The product $\gamma_1\cdots\gamma_m$ of hidden bits is the value at the Boolean point $\gamma$ of the polynomial $X_1\cdots X_m$.
The referee, however, will only be able to evaluate polynomials at points $\gamma+\text{(noise)}$.
We therefore replace the product by a polynomial that takes the same values on $\zo^m$ but is \emph{flat} around every Boolean point: its Taylor expansion there has no terms of degree $1,\dots,d$.

\begin{lemma}[Flat extension]\label{lem:flat}
Let $d\ge0$ and $m\ge0$ be integers and let
\[
  \varphi(X)=\sum_{j=d+1}^{2d+1}\binom{2d+1}{j}X^{j}(1-X)^{2d+1-j}\ \in K[X].
\]
Write $\varphi=\sum_{e=0}^{d}(\varphi_e+\varphi'_eX)(X^2-X)^e$ with $\varphi_e,\varphi'_e\in K$, and define
\begin{equation}\label{eq:Pm}
  P_m(X_1,\dots,X_m)=\sum_{\substack{e_1,\dots,e_m\ge0\\ e_1+\dots+e_m\le d}}\ \prod_{k=1}^{m}\,(\varphi_{e_k}+\varphi'_{e_k}X_k)\,(X_k^2-X_k)^{e_k}.
\end{equation}
Then $P_m$ is a symmetric polynomial of degree at most $m+2d$, and for every $c\in\zo^m$ and formal variables $Z=(Z_1,\dots,Z_m)$,
\begin{equation}\label{eq:flat}
  P_m(c+Z)=\prod_{k=1}^{m}c_k\;+\;\sum_{\nu\,:\,d<|\nu|\le m+2d}g_\nu(c)\,Z^{\nu},
\end{equation}
where $\nu$ ranges over exponent vectors in $\N^m$, $|\nu|=\sum_k\nu_k$, $Z^\nu=\prod_kZ_k^{\nu_k}$, and $g_\nu(c)\in K$.
\end{lemma}

\begin{proof}
The polynomial $\varphi$ is divisible by $X^{d+1}$.
By the binomial theorem, $1-\varphi=\sum_{j=0}^{d}\binom{2d+1}{j}X^j(1-X)^{2d+1-j}$, which is divisible by $(1-X)^{d+1}$.
Hence for $c\in\zo$,
\begin{equation}\label{eq:phi-flat}
  \varphi(c+Z)=c+(\text{terms of degree at least $d+1$ in $Z$}).
\end{equation}
Dividing repeatedly by the monic polynomial $X^2-X$ gives an expansion $\varphi=\sum_{e\ge0}r_e\cdot(X^2-X)^e$ with $\deg r_e\le1$, and $r_e=0$ for $e>d$ because $\deg\varphi\le2d+1$; this is the expansion in the statement.
Multiplying out,
\[
  \prod_{k=1}^{m}\varphi(X_k)=\sum_{e_1,\dots,e_m\in\{0,\dots,d\}}\ \prod_{k=1}^{m}(\varphi_{e_k}+\varphi'_{e_k}X_k)(X_k^2-X_k)^{e_k},
\]
and $P_m$ consists of the terms with $e_1+\dots+e_m\le d$.
Now substitute $X=c+Z$ with $c\in\zo^m$.
Each factor $X_k^2-X_k$ becomes $(2c_k-1)Z_k+Z_k^2$, which has no constant term, so every deleted term, having $e_1+\dots+e_m\ge d+1$, contributes only monomials of degree at least $d+1$ in $Z$.
By~\eqref{eq:phi-flat}, the full product $\prod_k\varphi(c_k+Z_k)$ equals $\prod_kc_k$ plus terms of degree at least $d+1$.
This proves~\eqref{eq:flat}.
A term of~\eqref{eq:Pm} has degree at most $\sum_k(1+2e_k)\le m+2d$, and the symmetry is clear.
\end{proof}

The important feature is the degree: flatness of order $d$ costs only $2d$ in the degree, independently of the number $m$ of variables.
\cnote{This replaces the construction $Q(\prod_iX_i)$ modulo the ideal generated by the $T_{\vec s}$ in the Overleaf draft. The polynomial $\varphi$ is the same $Q$; taking the product $\prod_i\varphi(X_i)$ instead of $\varphi(\prod_iX_i)$ gives an explicit formula with a two-line proof, and the product form is what Section~\ref{sec:time} needs.}

We use $P_m$ through its homogenization.
Let $D=m+2d$ and
\begin{equation}\label{eq:Ph}
  P^{\mathrm h}_m(z;y_1,\dots,y_m)
  =z^{D}P_m\!\left(\tfrac{y_1}{z},\dots,\tfrac{y_m}{z}\right)
  =\sum_{e_1+\dots+e_m\le d}z^{2(d-e_1-\dots-e_m)}\prod_{k=1}^{m}(\varphi_{e_k}z+\varphi'_{e_k}y_k)(y_k^2-zy_k)^{e_k},
\end{equation}
a homogeneous polynomial of degree $D$ in the variables $z,y_1,\dots,y_m$.
Substituting $y=zc+b$ in $z^DP_m(y/z)$ and using~\eqref{eq:flat} with $Z=b/z$ we obtain, for every $c\in\zo^m$, the polynomial identity
\begin{equation}\label{eq:flat-hom}
  P^{\mathrm h}_m(z;\,zc+b)=z^{D}\prod_{k=1}^{m}c_k\;+\;\sum_{\nu\,:\,d<|\nu|\le D}g_\nu(c)\,b^{\nu}z^{D-|\nu|}
\end{equation}
in the variables $z$ and $b=(b_1,\dots,b_m)$.
Read~\eqref{eq:flat-hom} as follows: if we know the Boolean point $c$ only in the form ``$z$ times $c$ plus noise $b$'', for a known scalar $z$, then evaluating $P^{\mathrm h}_m$ returns $z^D$ times the product $\prod_kc_k$, and the noise enters only through monomials of degree more than $d$ in $b$, each multiplied by a power of $z$ smaller than $z^{D-d}$.

\subsection{One stage}\label{sec:protocol-stage}

We now describe how the referee removes one term of large public degree.
Fix a stage $j$, a residual $C$ at stage $j$, and a large set $T$.
We use the following notation; see Figure~\ref{fig:stage}.
\begin{itemize}
\item $S=\{i_1<\dots<i_s\}$ consists of the $s=2\lfloor|T|/2\rfloor$ smallest elements of $T$, and $T_0=T\setminus S$. Thus $s$ is admissible and $|T_0|\le1$.
We index the coordinates of vectors in $\zo^s$ by the elements of $S$, and for $J\subseteq S$ we view $\chi_J$ as a character of $\zo^s$.
\item Let $d=\lfloor s/128\rfloor$. For this $s$, take the linear form $z$ with coefficients $\theta_1,\dots,\theta_s$ and the measures $\mu_m=\mu_{s,m}$ from the \hyperref[lem:correlation]{correlation lemma}.
\end{itemize}

\paragraph{What the referee can compute.}
Let $\sigma\in\zo^s$ and $\gamma\in\Lambda_j$.
From the words of stage $j$ the referee can form the signed combination
\begin{equation}\label{eq:y}
  y^{\sigma}_{\gamma}=\sum_{\ell=1}^{s}\theta_\ell\,(-1)^{\sigma_\ell}\,v_{i_\ell,\gamma}.
\end{equation}
Inserting~\eqref{eq:words} and~\eqref{eq:digits}, and using $(-1)^{\sigma_\ell}(-1)^{u_{i_\ell}}=(-1)^{(u_S\oplus\sigma)_\ell}$, we get
\begin{equation}\label{eq:y-honest}
  y^{\sigma}_{\gamma}=z(u_S\oplus\sigma)\cdot\gamma(\rho)+B^{\sigma}_{\gamma}(\rho),
  \qquad
  B^{\sigma}_{\gamma}:=\sum_{\ell=1}^{s}\theta_\ell\,(-1)^{\sigma_\ell}\sum_{\delta=0}^{w-1}2^{\delta}X_{\beta_{i_\ell,\gamma}[\delta]} .
\end{equation}
So $y^\sigma_\gamma$ is the hidden bit $\gamma(\rho)$, multiplied by the scalar $z(u_S\oplus\sigma)$ that the referee knows, plus a ``noise'' $B^\sigma_\gamma(\rho)=\sum_\ell\theta_\ell(-1)^{\sigma_\ell}\beta_{i_\ell,\gamma}$.
Two features of the noise are crucial.
It is a linear form in the labels of stage $j+1$, so it is again made of hidden bits.
And it \emph{does not depend on $u$}: flipping the sign of a word has the same effect on the first summand as flipping the corresponding bit of $u$, and in this way the referee, who holds a single $u$, obtains a noisy copy of $\gamma(\rho)$ for \emph{every} point $q=u_S\oplus\sigma$ of the cube $\zo^s$, with a noise that depends only on~$\sigma$.

\paragraph{The referee's value.}
For a polynomial $C$ in the variables $X_\gamma$, $\gamma\in\Lambda_j$, a scalar $z$ and a vector $y=(y_\gamma)_{\gamma\in\Lambda_j}$, we define $\cP_m[C](z,y)$ by linearity in $C$ and, on monomials, by
\begin{equation}\label{eq:cP}
  \cP_m\bigl[X_{\gamma_1}\cdots X_{\gamma_{m'}}\bigr](z,y)=
  \begin{cases}
    P^{\mathrm h}_m(z;y_{\gamma_1},\dots,y_{\gamma_m}) & \text{if $m'=m$,}\\
    0 & \text{otherwise.}
  \end{cases}
\end{equation}
This is well defined because $P^{\mathrm h}_m$ is symmetric in $y_1,\dots,y_m$.
In words, $\cP_m[C]$ applies the flat extension to every monomial of $C$ with exactly $m$ factors.
For $C=C_T$ and a prefix $\tau=(u,v)$ the referee computes
\begin{equation}\label{eq:pub}
  \Pub_T(\tau)=\chi_S(u)\sum_{\sigma\in\zo^s}\ \sum_{m=0}^{3n}\mu_m(u_S\oplus\sigma)\,\cP_m[C_T]\bigl(z(u_S\oplus\sigma),\,y^{\sigma}\bigr),
\end{equation}
where $y^\sigma=(y^\sigma_\gamma)_{\gamma\in\Lambda_j}$ is given by~\eqref{eq:y}.
(We will only apply this to polynomials of degree at most $3n$; a monomial without labels is a public constant $c$ and contributes $\chi_S(u)\,c$.)

\paragraph{What the value is.}
By~\eqref{eq:y-honest}, for a fixed seed the value $\Pub_T(\tau(x,\rho))$ depends on $x$ only through $u_S$, and we can expand it in the characters $\chi_J(u)$, $J\subseteq S$.
The coefficients are the values at $\rho$ of the polynomials
\begin{equation}\label{eq:chat}
  \hC_{T,J}=2^{-s}\!\!\sum_{\xi,\sigma\in\zo^s}\!\!\chi_{S\setminus J}(\xi)\sum_{m=0}^{3n}\mu_m(\xi\oplus\sigma)\,
  \cP_m[C_T]\Bigl(z(\xi\oplus\sigma),\,\bigl(z(\xi\oplus\sigma)X_\gamma+B^{\sigma}_{\gamma}\bigr)_{\gamma\in\Lambda_j}\Bigr)
\end{equation}
in the variables $X_\gamma$, $\gamma\in\Lambda_{j+1}$.

\begin{lemma}[One stage]\label{lem:stage}
Let $C_T$ be a polynomial of degree at most $3n$ in the variables $X_\gamma$, $\gamma\in\Lambda_j$, and let $T$, $S$, $T_0$, $s$, $d$ be as above.
Then for all $x\in\zo^n$ and $\rho\in\Omega$, with $\tau=\tau(x,\rho)$ and $u=x\oplus\alpha$:
\begin{enumerate}[label=\textup{(\alph*)}]
\item $\Pub_T(\tau)=\sum_{J\subseteq S}\chi_J(u)\,\hC_{T,J}(\rho)$;
\item $\hC_{T,S}(\rho)=C_T(\rho)$;
\item $\hC_{T,J}(\rho)=0$ for every $J\subsetneq S$ with $|J|\ge s-d$;
\item $\deg\hC_{T,J}\le\deg C_T+2d$ for every $J\subseteq S$, and $\hC_{T,J}$ depends $K$-linearly on $C_T$.
\end{enumerate}
Consequently,
\begin{equation}\label{eq:stage-identity}
  \chi_T(u)\,C_T(\rho)=\chi_{T_0}(u)\,\Pub_T(\tau)\;-\!\!\sum_{\substack{J\subseteq S\\ |J|\le s-d-1}}\!\!\chi_{T_0\cup J}(u)\,\hC_{T,J}(\rho).
\end{equation}
\end{lemma}

The identity~\eqref{eq:stage-identity} is the heart of the protocol.
It replaces the term $\chi_T(u)C_T(\rho)$ of public degree $|T|$ by a value that the referee can compute from the prefix, and by new terms of the form~\eqref{eq:term} whose public degree is at most $|T|-d-1$.
The price is that the new coefficients involve the pads of stage $j$, and that their hidden degree is larger by $2d$.

\begin{figure}[ht]
\centering
\fbox{\begin{minipage}{0.94\linewidth}
\small
\textbf{One stage, for one term $\chi_T(u)\cdot X_{\gamma_1}\cdots X_{\gamma_m}$ with $|T|\ge\tst$.}
\smallskip

\begin{tabular}{@{}p{0.47\linewidth}@{\quad}p{0.47\linewidth}@{}}
\textbf{Sent} (for all $i\in[n]$ and $\gamma\in\Lambda_j$; the same words serve all terms):
\[
  v_{i,\gamma}=\beta_{i,\gamma}+(-1)^{u_i}\gamma(\rho)
\]
\textbf{Referee}, for every sign pattern $\sigma\in\zo^s$:
\[
  y^\sigma_k=\sum_{\ell\le s}\theta_\ell(-1)^{\sigma_\ell}v_{i_\ell,\gamma_k}
\]
\[
  \Pub=\chi_S(u)\sum_{\sigma}\mu_m(q)\,P^{\mathrm h}_m\bigl(z(q);y^\sigma_1,\dots,y^\sigma_m\bigr),
\]
where $q=u_S\oplus\sigma$.
&
\textbf{Why it works:}\quad $y^\sigma_k=z(q)\,\gamma_k(\rho)+b^\sigma_k$, so by~\eqref{eq:flat-hom}
\[
  P^{\mathrm h}_m=z(q)^D\prod_k\gamma_k(\rho)+\sum_{|\nu|>d}g_\nu\,(b^\sigma)^\nu z(q)^{D-|\nu|}.
\]
By~\eqref{eq:M1}, $\mu_m$ has correlation $1$ with $z^D$.
By~\eqref{eq:M2}, it has correlation $0$ with every $Qz^e$ for
$\deg Q\le d$ and $0\le e<D-d$. Since the noise $b^\sigma$ is
independent of $u$, every surviving error term has public degree
less than $s-d$.
\end{tabular}

\smallskip
\textbf{Result:}\quad $\chi_T(u)\prod_k\gamma_k(\rho)=\chi_{T_0}(u)\,\Pub\;-\;(\text{terms of public degree}\le|T|-d-1\text{ and hidden degree}\le m+2d)$.
\end{minipage}}
\caption{One stage of the reduction. Here $S\subseteq T$ consists of the $s=2\lfloor|T|/2\rfloor$ smallest elements of $T$, $T_0=T\setminus S$, $d=\lfloor s/128\rfloor$ and $D=m+2d$.}
\label{fig:stage}
\end{figure}

\begin{proof}[Proof of Lemma~\ref{lem:stage}]
(a) Fix $\rho$.
By~\eqref{eq:y-honest}, $\Pub_T(\tau(x,\rho))=G_\rho(u_S)$ for the function $G_\rho\colon\zo^s\to K$ given by
\[
  G_\rho(\xi)=\chi_S(\xi)\sum_{\sigma}\sum_{m}\mu_m(\xi\oplus\sigma)\,\cP_m[C_T]\Bigl(z(\xi\oplus\sigma),\,\bigl(z(\xi\oplus\sigma)\gamma(\rho)+B^\sigma_\gamma(\rho)\bigr)_{\gamma}\Bigr).
\]
The Fourier coefficient of $G_\rho$ at $J\subseteq S$ is $2^{-s}\sum_\xi\chi_J(\xi)G_\rho(\xi)$, which equals $\hC_{T,J}(\rho)$ because $\chi_J\chi_S=\chi_{S\setminus J}$.

(b), (c) Both sides of the claims are linear in $C_T$, so we may assume that $C_T=X_{\gamma_1}\cdots X_{\gamma_m}$ is a monomial with $m\le3n$ (repetitions among the $\gamma_k$ are allowed).
Put $c_k=\gamma_k(\rho)\in\zo$ and $D=m+2d$.
By~\eqref{eq:flat-hom} with $z=z(\xi\oplus\sigma)$ and $b_k=B^\sigma_{\gamma_k}(\rho)$,
\begin{equation}\label{eq:G-expansion}
  G_\rho(\xi)=\chi_S(\xi)\prod_{k}c_k\sum_{\sigma}\mu_m(\xi\oplus\sigma)\,z(\xi\oplus\sigma)^{D}
  \;+\!\!\sum_{\nu\,:\,d<|\nu|\le D}\!\!g_\nu(c)\sum_{\sigma}\bigl(b^{\sigma}\bigr)^{\nu}\cdot\chi_S(\xi)\,\mu_m(\xi\oplus\sigma)\,z(\xi\oplus\sigma)^{D-|\nu|}.
\end{equation}
When $\sigma$ ranges over $\zo^s$ so does $\xi\oplus\sigma$, so by~\eqref{eq:M1} the first term is $\chi_S(\xi)\prod_kc_k=\chi_S(\xi)\,C_T(\rho)$.
It contributes $C_T(\rho)$ to the coefficient at $S$ and nothing to the other coefficients.

Consider the term of~\eqref{eq:G-expansion} for some $\nu$ and $\sigma$.
The factor $g_\nu(c)(b^\sigma)^\nu$ does not depend on $\xi$.
The remaining factor is $\chi_S(\sigma)\,\psi_e(\xi\oplus\sigma)$, where $e=D-|\nu|\in\{0,\dots,D-d-1\}$ and
\[
  \psi_e(q)=\chi_S(q)\,\mu_m(q)\,z(q)^{e}.
\]
The Fourier coefficient of $\psi_e$ at $J\subseteq S$ is $2^{-s}\sum_q\chi_{S\setminus J}(q)\,\mu_m(q)\,z(q)^e$.
If $|J|\ge s-d$, then $\chi_{S\setminus J}(q)=\prod_{\ell\in S\setminus J}(1-2q_\ell)$ is a polynomial of degree at most $d$ in $q$, and the coefficient vanishes by~\eqref{eq:M2}.
A shift by $\sigma$ multiplies each Fourier coefficient by a sign.
Hence no term with $|\nu|>d$ contributes to a coefficient at a set $J$ with $|J|\ge s-d$.
This proves (b) and (c).

(d) The polynomial $P^{\mathrm h}_m$ has degree $m+2d$, and in~\eqref{eq:chat} its arguments are scalars and linear forms in the variables.
Linearity in $C_T$ is clear from~\eqref{eq:chat}.

Finally,~\eqref{eq:stage-identity} follows from (a)--(c) after multiplication by $\chi_{T_0}(u)$, since $T_0$ and $S$ are disjoint.
\end{proof}

\begin{remark}\label{rem:stage-values}
Statements (b) and (c) are about \emph{values} at seeds, not about the formal polynomials: the identity~\eqref{eq:flat-hom} holds only at Boolean points $c$.
This is all we need.
Note also that for $|\nu|=D$ the exponent $e$ is $0$; this is why~\eqref{eq:M2} must include $e=0$.
\end{remark}

\subsection{The reduction phase and the structure theorem}\label{sec:protocol-structure}

We apply Lemma~\ref{lem:stage} to all large sets at once, with the same words.
For $j=0,\dots,R-1$ define
\begin{equation}\label{eq:update}
  a^{(j+1)}=a^{(j)}+\sum_{|T|\ge\tst}\chi_{T_0}(u)\,\Pub_T,
  \qquad
  C^{(j+1)}_{T'}=\ind{|T'|<\tst}\cdot C^{(j)}_{T'}-\sum_{(T,J)}\hC_{T,J}\qquad(T'\subseteq[n]),
\end{equation}
where $\Pub_T$ and $\hC_{T,J}$ are formed from $C_T=C^{(j)}_T$ and the words of stage $j$, and the last sum is over all pairs with $|T|\ge\tst$, $J\subseteq S$, $|J|\le s-d-1$ and $T_0\cup J=T'$ (here $S$, $T_0$, $s$, $d$ belong to $T$).
In words: small sets are kept, every large set is processed by Lemma~\ref{lem:stage}, and the new terms are collected.

\begin{lemma}[Invariants]\label{lem:invariants}
For every $j\in\{0,\dots,R\}$ the following hold.
\begin{enumerate}[label=\textup{(\alph*)}]
\item The invariant~\eqref{eq:invariant} holds for $a^{(j)}$ and $C^{(j)}$.
\item $\deg C^{(j)}_T\le 3n-2|T|$ for every $T\subseteq[n]$.
\item If\/ $T$ is large and $C^{(j)}_T\ne0$, then $|T|-1\le\bigl(\tfrac{127}{128}\bigr)^{j}(n-1)$.
\end{enumerate}
In particular, $C^{(R)}_T=0$ for every large set $T$.
\end{lemma}

Thus the quantity ``hidden degree plus twice the public degree'' never exceeds its initial maximum $3n$, and the largest public degree shrinks by a constant factor per stage.

\begin{proof}
For $j=0$, (a) is~\eqref{eq:initial}, (b) holds because $\deg C^{(0)}_T\le|T|\le n$, and (c) is trivial.
Assume the statements for $j$.
By (b), every $C^{(j)}_T$ has degree at most $3n$, so Lemma~\ref{lem:stage} applies to all large $T$, and summing~\eqref{eq:stage-identity} over them gives (a) for $j+1$.
For (b), let $T'=T_0\cup J$ with $(T,J)$ as in~\eqref{eq:update}.
Then $|T'|\le|T|-d-1$, and by Lemma~\ref{lem:stage}(d),
\[
  \deg\hC_{T,J}\le 3n-2|T|+2d\le 3n-2|T'|-2 .
\]
A polynomial $C^{(j)}_{T'}$ that is kept satisfies the bound by the induction hypothesis, so (b) holds for $j+1$.
For (c), if $T'$ is large and $C^{(j+1)}_{T'}\ne0$, then $T'=T_0\cup J$ for a large $T$ with $C^{(j)}_T\ne0$.
Since $d+1>s/128\ge(|T|-1)/128$, we get $|T'|-1\le|T|-1-(d+1)<\tfrac{127}{128}(|T|-1)$.

Finally, $(\frac{127}{128})^R\le e^{-R/128}\le1/n$, so for $j=R$ the bound in (c) is less than $1$, whereas $|T|-1\ge\tst-1\ge1$ for a large set.
\end{proof}

After the last stage only small sets remain.
We put
\begin{equation}\label{eq:af-cf}
  a_f=a^{(R)}\colon\Omega\to K,
  \qquad
  c_f(\rho)=\bigl(C^{(R)}_T(\rho)\bigr)_{T\in\cT}\in K^{\cT},
  \qquad
  \chi(u)=\bigl(\chi_T(u)\bigr)_{T\in\cT}\in\{1,-1\}^{\cT},
\end{equation}
and write $\ip{c}{c'}=\sum_{T\in\cT}c_Tc'_T$.

The following theorem summarizes the reduction phase.
It says that $f(x)$ is the sum of a function of the prefix, which is uniformly distributed, and of a function that has low degree in $u$ for every fixed seed. We single out this statement, since this is what we need for application beyond PSM protocols.

\begin{theorem}[Structure theorem]\label{thm:structure}
Let $n\ge16$, and let $K$, $\Omega$, $\tau$, $\cT$ and $\chi$ be as above.
For every $f\colon\zo^n\to K$ there are maps $a_f\colon\Omega\to K$ and $c_f\colon\Omega\to K^{\cT}$ with the following properties.
\begin{enumerate}[label=\textup{(\roman*)}]
\item \textup{(Decoding.)} For all $x\in\zo^n$ and $\rho=(\alpha,\beta)\in\Omega$, with $u=x\oplus\alpha$,
\begin{equation}\label{eq:decoding}
  f(x)=a_f\bigl(\tau(x,\rho)\bigr)+\ip{c_f(\rho)}{\chi(u)} .
\end{equation}
\item \textup{(Uniform prefix.)} For every fixed $x$, the map $\rho\mapsto\tau(x,\rho)$ is a bijection of\/ $\Omega$.
\item \textup{(Linearity.)} For fixed $\tau$ and $\rho$, the values $a_f(\tau)$ and $c_f(\rho)$ are $K$-linear in $f$.
\item \textup{(Size.)} Both $\log|\Omega|$ and $|\cT|\cdot w$ are at most $2^{O(\log^2n)}$.
\item \textup{(Time.)} Given the truth table of $f$, each of $a_f(\tau)$ and $c_f(\rho)$ can be computed in time $2^{O(n)}$.
\end{enumerate}
\end{theorem}

\begin{proof}
With the definitions~\eqref{eq:af-cf}, (i) is the invariant~\eqref{eq:invariant} for $j=R$ together with the last statement of Lemma~\ref{lem:invariants}, and (ii) is Lemma~\ref{lem:bijection}.

(iii) The initial residual~\eqref{eq:C0} is linear in $f$.
The maps $C_T\mapsto\Pub_T$ and $C_T\mapsto\hC_{T,J}$ are linear by~\eqref{eq:pub} and~\eqref{eq:chat}, and the choice of $S$ and the measures are independent of $f$.
By induction on $j$, the function $a^{(j)}$ and the polynomials $C^{(j)}_T$ are linear in $f$.

(iv) By~\eqref{eq:prefix-length}, $\log|\Omega|\le n(1+nw)^R$.
Since $w\le n$ and $R=O(\log n)$, this is $2^{O(\log^2n)}$.
Also $|\cT|\cdot w\le n(n+1)^{\tst}=2^{O(\log^2n)}$.

(v) is proved in Section~\ref{sec:time}.
\end{proof}

\cnote{This is Proposition~1 of the applications file. Its proof is now the reduction phase itself: (i)--(iv) are proved here with complete formulas, and only the running time (v) is deferred to Section~\ref{sec:time}, which reuses the formulas \eqref{eq:pub}, \eqref{eq:chat}, \eqref{eq:update} instead of re-deriving the protocol.}

\subsection{The terminal phase and the main theorem}\label{sec:protocol-terminal}

It remains to deliver the low-degree remainder $\ip{c_f(\rho)}{\chi(u)}=\sum_{T\in\cT}c_{f,T}(\rho)\,\chi_T(u)$ of~\eqref{eq:decoding}.
The players know every coefficient $c_{f,T}(\rho)$, and the referee knows $u$.
The individual terms must stay hidden, since they depend on the seed in a complicated way; only their sum is determined by $f(x)$ and the prefix.
The complete protocol is given in Figure~\ref{fig:protocol}.

\begin{figure}[ht]
\centering
\fbox{\begin{minipage}{0.94\linewidth}
\small
\textbf{Protocol $\Pi_f$} for $f\colon\zo^n\to K$.\quad Public: $K=\Fp$, the coefficients and measures of the \hyperref[lem:correlation]{correlation lemma}, the maps $a_f$, $c_f$.
\smallskip

\textbf{Shared randomness.} A uniform seed $\rho=(\alpha,\beta)\in\Omega$; a uniform vector $(\kappa_T)_{T\in\cT}\in K^{\cT}$ subject to $\sum_T\kappa_T=0$; fresh randomness for one instance of the lookup protocol (Lemma~\ref{lem:lookup}) for every nonempty $T\in\cT$.
\smallskip

\textbf{Reduction phase.} Player $i$ sends $u_i=x_i\oplus\alpha_i$ and, for every stage $j<R$ and every $\gamma\in\Lambda_j$, the word $v_{i,\gamma}=\beta_{i,\gamma}+(-1)^{u_i}\gamma(\rho)$.
\smallskip

\textbf{Terminal phase.} For every $T\in\cT$ let $W_T=\kappa_T+c_{f,T}(\rho)\,\chi_T(u)\in K$.
Player~$1$ sends $W_\emptyset$.
For every nonempty $T\in\cT$, the players in $T$ run the lookup protocol with $A=\Z_2$, $V=(K,+)$, the table $b_T(e)=\kappa_T+(-1)^{e}\,c_{f,T}(\rho)$ and the inputs $y_i=u_i$, $i\in T$; it delivers $b_T\bigl(\sum_{i\in T}u_i\bigr)=W_T$.
\smallskip

\textbf{Referee.} Computes $a_f(\tau)$ from the prefix $\tau=(u,v)$, recovers all $W_T$, and outputs $a_f(\tau)+\sum_{T\in\cT}W_T$.
\end{minipage}}
\caption{The complete protocol. All messages are sent simultaneously, and every message of player $i$ depends only on $x_i$ and on the shared randomness.}
\label{fig:protocol}
\end{figure}

\begin{theorem}[Main theorem, detailed version]\label{thm:main-formal}
For every $n\ge16$ and every $f\colon\zo^n\to\zo$, the protocol $\Pi_f$ is a perfectly correct and perfectly private $n$-party PSM protocol for $f$ in which every player holds one bit.
Its communication complexity and its randomness complexity are $2^{O(\log^2n)}$.
Given the truth table of $f$, the players and the referee can be implemented in time $2^{O(n)}$.
\end{theorem}

\begin{proof}
\emph{Correctness.}
By Lemma~\ref{lem:lookup}(a) the referee recovers every $W_T$, and by~\eqref{eq:decoding}
\[
  a_f(\tau)+\sum_{T\in\cT}W_T=a_f(\tau)+\ip{c_f(\rho)}{\chi(u)}+\sum_{T\in\cT}\kappa_T=f(x).
\]

\emph{Privacy.}
Fix an input $x$.
We describe the distribution of the transcript in three steps and observe that each step depends on $x$ only through $f(x)$.
First, by Lemma~\ref{lem:bijection} the prefix $\tau=(u,v)$ is uniform in $\Omega$.
Second, condition on the seed $\rho$, and hence on $\tau$.
The vector $(W_T)_{T\in\cT}$ is the sum of a fixed vector and of the uniform zero-sum vector $\kappa$, so it is uniform among the vectors in $K^{\cT}$ whose coordinates sum to $\sum_Tc_{f,T}(\rho)\chi_T(u)=f(x)-a_f(\tau)$.
This conditional distribution depends only on $\tau$ and $f(x)$.
Third, condition in addition on $\kappa$.
Then the tables $b_T$ and the inputs of the lookup instances are fixed, the instances use independent randomness, and by Lemma~\ref{lem:lookup}(b) the messages of the instance for $T$ are distributed as $\Sim(W_T)$.
Therefore the following simulator reproduces the distribution of the transcript from $f(x)$: sample $\tau\in\Omega$ uniformly, compute $a_f(\tau)$, sample $(W_T)_{T}$ uniformly with sum $f(x)-a_f(\tau)$, and run $\Sim(W_T)$ independently for every nonempty $T\in\cT$.

\emph{Complexity.}
The prefix has $n(1+nw)^R$ bits by~\eqref{eq:prefix-length}.
By Lemma~\ref{lem:lookup}(c), the terminal phase has at most $w+\sum_{T\in\cT}\bigl(|T|+2|T|w\bigr)\le3\tst w\,|\cT|$ bits.
Both are $2^{O(\log^2n)}$ by Theorem~\ref{thm:structure}(iv), and the same bounds hold for the number of random bits and field elements.
The messages of player $i$ are $u_i$, her words and her lookup messages; they are determined by $x_i$ and the shared randomness, because the coefficients $c_{f,T}(\rho)$ depend only on the seed.
The statement about the running time follows from Theorem~\ref{thm:structure}(v): the players need the $|\cT|$ coefficients $c_{f,T}(\rho)$ and the referee needs $a_f(\tau)$.
\end{proof}

For $1\le n<16$, extend $f$ to $16$ bits by ignoring the last $16-n$ coordinates. Run the protocol of Theorem~\ref{thm:main-formal} with these extra input bits fixed to zero, and have player~1 send the extra players' messages. The transcript has the law of the padded instance, so correctness and privacy carry over. Communication and randomness are bounded by a constant.
This completes the proof of Theorem~\ref{thm:main}.

We end this section with some remarks.

\begin{remark}[Larger outputs]\label{rem:outputs}
Nothing in the proof uses that $f$ is Boolean: $\Pi_f$ is a PSM protocol for every $f\colon\zo^n\to K$.
A function with values in $\zo^{k}$ can be handled by running the protocol for each output bit with independent randomness.
\end{remark}

\begin{remark}[Randomness]\label{rem:randomness}
The shared randomness of $\Pi_f$ contains uniform elements of $\Fp$, so the number of random strings is not a power of two.
This is allowed by our definition, and it is harmless in the applications of Section~\ref{sec:app}.
\cnote{The notes (\texttt{notes/dre\_applications\_2026\_11\_22.tex}, Appendix on fair coins) convert the randomness to fair bits by running two instances with two distinct good primes and a mode bit. I left this out. Add it if a referee asks for uniform random bits.}
\end{remark}

\begin{remark}[Where the bound comes from]\label{rem:bound}
Each stage multiplies the number of labels by $1+nw=n^{O(1)}$, because every hidden bit is masked for every player, and there are $\Theta(\log n)$ stages.
The terminal phase enumerates all $n^{O(\log n)}$ sets of size $O(\log n)$.
Both costs are $n^{\Theta(\log n)}$.
Improving the bound to $n^{o(\log n)}$ along these lines would require a more economical family of masked products as well as a more economical terminal phase.
\cnote{Sections~9--11 of the source write-up (\texttt{notes/dre\_source\_pdfs/whole\_monomial\_psm.pdf}) prove that both steps are tight within this framework (Propositions~4--6 there). They could become a short ``limitations'' section; I did not include them.}
\end{remark}

\section{The correlation lemma}\label{sec:correlation}

In this section we prove the correlation lemma (Lemma~\ref{lem:correlation}).
We first construct the measures over the rationals (Proposition~\ref{prop:rational-tables}) and then reduce them modulo a suitable prime (Section~\ref{sec:correlation-prime}).

\paragraph{The idea.}

We are trying to find an integer linear form $z$ on $\zo^s$ and signed weights $\mu$
whose correlation with $z^D$ is $1$ and whose correlation with every
$Qz^e$ is $0$ for $\deg Q\le d$ and $0\le e<D-d$.

For each $r=0,\ldots,D$, we construct signed weights $\nu_r$ of total
mass $1$ supported on the level set $\{q:z(q)=z(0)-2r\}$. For every
$Q$ of degree at most $d$, we show that its correlation with $\nu_r$,
\[
  P_Q(r)=\sum_{q\in\zo^s}\nu_r(q)Q(q),
\]
is a polynomial in $r$ of degree at most $d$. The correlation of
$\nu_r$ with $Qz^e$ is therefore $(z(0)-2r)^e P_Q(r)$. When
$e<D-d$, this polynomial has degree less than $D$, so its $D$th
finite difference vanishes. The correlation with $z^D$ is
$(z(0)-2r)^D$, whose $D$th finite difference is $(-2)^D D!$.
Hence the desired weights are
\[
  \mu=\frac{1}{(-2)^D D!}
      \sum_{r=0}^D(-1)^{D-r}\binom Dr\,\nu_r .
\]

The level sets are produced by a construction of Sherstov~\cite{Sherstov13,Sherstov21}.
On the first half of the coordinates we take a \emph{random} subset sum modulo $M>D$.
Its fibers are pseudorandom subsets of the cube, and each of them supports a signed measure that agrees with the uniform distribution of the cube on all polynomials of degree at most $d$ (Steps 1 and 2).
The second half of the coordinates is used to turn the congruence modulo $M$ into an equation over the integers: we subtract $M$ times the number of ones of a string whose Hamming weight is the ``carry'' (Step 3).
\cnote{Attribution, checked against the arXiv versions. In \cite{Sherstov13} (arXiv:0910.4224) the random weights modulo $2^{k+1}$ are Theorem~3.3, the distributions on the fibers that agree on all polynomials of low degree are Theorem~4.3, and the lift with a second block of variables is Section~5 (Theorem~5.2). So the pointer of the source write-up, ``Theorem~4.3 and Section~5'', is right for that version. In \cite{Sherstov21} (arXiv:1902.01765) the corresponding statements are Lemma~4.4 and Theorem~4.7, for explicit weights; I could not confirm the pointer ``Lemma~4.7 and the proof of Theorem~4.22'' of \texttt{masked\_count\_square\_log\_quadrature.tex}. I did not see the journal versions, whose numbering may differ, so the text cites both papers without theorem numbers. Because the weights of \cite{Sherstov21} are explicit, they might replace the search for weights in Proposition~\ref{prop:time-params}; I did not check whether the parameters there suffice.}

\begin{proposition}\label{prop:rational-tables}
Let $b\ge64$ be an integer, $s=2b$, $d=\lfloor b/64\rfloor$ and $M=2^{d+1}$.
There are integers $\omega_1,\dots,\omega_b\in\{0,\dots,M-1\}$ and nonzero integers $\Delta_0,\dots,\Delta_{M-1}$ with
\begin{equation}\label{eq:Delta-bound}
  \sum_{r=0}^{M-1}\log|\Delta_r|\le 2^{b}
\end{equation}
such that the following holds for the weights $\theta=(\omega_1,\dots,\omega_b,-M,\dots,-M)\in\Z^{s}$ and the form $z(q)=\sum_{\ell=1}^s\theta_\ell(-1)^{q_\ell}$.
For every integer $D$ with $0\le D<M$ there is a signed measure $\mu_D\colon\zo^s\to\Q$ such that
\begin{enumerate}[label=\textup{(\alph*)}]
\item $\sum_{q}\mu_D(q)\,z(q)^{D}=1$;
\item $\sum_{q}\mu_D(q)\,Q(q)\,z(q)^{e}=0$ for every $Q\colon\zo^s\to\Q$ of degree at most $d$ and every integer $e$ with $0\le e\le D-d-1$;
\item for every $q$, the denominator of $\mu_D(q)$ divides $2^{D}\cdot D!\cdot b!\cdot\prod_{r=0}^{D}\Delta_r$.
\end{enumerate}
\end{proposition}

The rest of this section up to Section~\ref{sec:correlation-prime} is devoted to the proof.
We fix $b$, $d$ and $M$ as in the proposition and put
\[
  a=2^{b}/M,\qquad \mathcal{I}=\{I\subseteq[b]:|I|\le d\},\qquad H=|\mathcal{I}|=\sum_{i=0}^{d}\binom bi .
\]
We will use that
\begin{equation}\label{eq:H-bound}
  H\le 4^{d}\,(5/4)^{b}\le 2^{3b/8}.
\end{equation}
Indeed, $\sum_{i\le d}\binom bi\le\sum_{i}\binom bi4^{d-i}=4^d(5/4)^b$, and $4^d\le2^{b/32}$ and $(5/4)^{32}<2^{11}$.

\subsection{Step 1: random weights and the Gram matrices of the fibers}\label{sec:correlation-gram}

Choose $\omega_1,\dots,\omega_b$ independently and uniformly in $\Z/M\Z$, and for a residue $r\in\Z/M\Z$ let
\[
  F_r=\{X\in\zo^b:\omega\cdot X\equiv r\pmod M\}
\]
be the corresponding \emph{fiber}; here $\omega\cdot X=\sum_i\omega_iX_i$.
Consider the integer matrix $V_r$ with rows indexed by $\mathcal{I}$ and columns indexed by $F_r$,
\[
  (V_r)_{I,X}=\chi_I(X),\qquad I\in\mathcal{I},\ X\in F_r,
\]
and its Gram matrix $G_r=V_rV_r^{\mathsf T}$.
Thus $V_r$ lists the characters of degree at most $d$, restricted to the fiber, and
\[
  (G_r)_{I,I'}=\sum_{X\in F_r}\chi_I(X)\chi_{I'}(X)=\sum_{X\in F_r}\chi_{I\triangle I'}(X).
\]
If the fiber were all of $\zo^b$, the Gram matrix would be $2^b$ times the identity.
We show that for a suitable $\omega$ every $G_r$ is close to $a$ times the identity matrix $\mathrm{Id}_H$, where $a=2^b/M$ is the average size of the $M$ fibers.

\begin{lemma}\label{lem:frobenius}
We have
\begin{equation}\label{eq:frobenius}
  \mathbb{E}_\omega\sum_{r\in\Z/M\Z}\bigl\|G_r-a\,\mathrm{Id}_H\bigr\|_{\mathrm F}^2<a^2,
\end{equation}
where $\|\cdot\|_{\mathrm F}$ is the Frobenius norm.
Consequently there is a choice of $\omega$ for which all the matrices $G_r$, $r\in\Z/M\Z$, are invertible.
\end{lemma}

\begin{proof}
We first show that the indicators $\ind{X\in F_r}$ behave like independent events.
If $X\ne0$, then $\omega\cdot X$ is uniform modulo $M$, because some $\omega_i$ with $X_i=1$ is uniform and independent of the rest.
Moreover, for distinct nonzero $X,X'$ the pair $(\omega\cdot X,\omega\cdot X')$ is uniform in $(\Z/M\Z)^2$.
Indeed, exchanging $X$ and $X'$ if necessary, there is a coordinate $i$ with $X_i=1$ and $X'_i=0$, and there is a coordinate $j\ne i$ with $X'_j=1$.
Condition on all $\omega_k$ with $k\notin\{i,j\}$.
Then $\omega\cdot X'$ is a constant plus $\omega_j$, and $\omega\cdot X$ is a constant plus $X_j\omega_j+\omega_i$; so $\omega\cdot X'$ is uniform, and given $\omega_j$, the sum $\omega\cdot X$ is uniform.
In particular, for a fixed $r$ the indicators $\ind{X\in F_r}$, $X\ne0$, are pairwise independent and each equals $1$ with probability $1/M$, while $\ind{0\in F_r}=\ind{r=0}$ is constant.

Now fix $r$ and $I,I'\in\mathcal{I}$, let $U=I\triangle I'$, and consider the entry $Z=(G_r)_{I,I'}=\sum_X\chi_U(X)\ind{X\in F_r}$.
Its expectation is
\[
  \mathbb{E}Z=\frac1M\sum_{X\ne0}\chi_U(X)+\ind{r=0}=\frac1M\sum_{X}\chi_U(X)-\frac1M+\ind{r=0}
  =a\,\ind{I=I'}+\ind{r=0}-\frac1M ,
\]
since the sum of a character over the cube is $2^b$ if the character is trivial and $0$ otherwise.
By pairwise independence,
\[
  \Var Z=\sum_{X\ne0}\Var\ind{X\in F_r}=(2^b-1)\Bigl(\frac1M-\frac1{M^2}\Bigr)\le a .
\]
Hence
\[
  \mathbb{E}\bigl(Z-a\,\ind{I=I'}\bigr)^2=\Var Z+\bigl(\mathbb{E}Z-a\,\ind{I=I'}\bigr)^2\le a+\Bigl(\ind{r=0}-\frac1M\Bigr)^2 .
\]
Summing over the $M$ residues gives at most $aM+(1-\frac1M)^2+\frac{M-1}{M^2}=2^b+1-\frac1M<2^b+1$, and summing over the $H^2$ entries we obtain
\[
  \mathbb{E}\sum_r\bigl\|G_r-a\,\mathrm{Id}_H\bigr\|_{\mathrm F}^2\le H^2(2^b+1).
\]
By~\eqref{eq:H-bound} and $M^2=2^{2d+2}\le4\cdot2^{b/32}$,
\[
  \frac{H^2(2^b+1)}{a^2}\le\frac{2^{3b/4}\cdot2^{b+1}\cdot4\cdot2^{b/32}}{2^{2b}}=8\cdot2^{-7b/32}<1
\]
for $b\ge64$.
This proves~\eqref{eq:frobenius}.

Fix $\omega$ such that the sum in~\eqref{eq:frobenius} is less than $a^2$.
If some $G_r$ were singular, there would be a unit vector $x$ with $G_rx=0$, and then
\[
  \bigl\|G_r-a\,\mathrm{Id}_H\bigr\|_{\mathrm F}\ge\bigl\|(G_r-a\,\mathrm{Id}_H)x\bigr\|_2=a ,
\]
because the Frobenius norm dominates the operator norm. This contradicts the choice of $\omega$.
\end{proof}

From now on we fix $\omega$ as in Lemma~\ref{lem:frobenius}, represent each $\omega_i$ by an integer in $\{0,\dots,M-1\}$, and put
\[
  \Delta_r=\det G_r\ne0,\qquad r=0,\dots,M-1 .
\]
The entries of $G_r$ are integers of absolute value at most $|F_r|\le2^b$, so by Hadamard's inequality $|\Delta_r|\le(\sqrt H\,2^b)^H$ and $\log|\Delta_r|\le H(b+\tfrac12\log H)\le2bH$.
By~\eqref{eq:H-bound}, $\sum_r\log|\Delta_r|\le M\cdot2b\cdot2^{3b/8}\le4b\cdot2^{b/64+3b/8}\le2^b$ for $b\ge64$, which is~\eqref{eq:Delta-bound}.

\subsection{Step 2: a signed measure on every fiber}\label{sec:correlation-fibers}

Since $G_r=V_rV_r^{\mathsf T}$ is invertible, the matrix $V_r$ has full row rank.
Let $e_\emptyset\in\Q^{\mathcal{I}}$ be the unit vector of the empty set and define
\[
  \sigma_r=V_r^{\mathsf T}G_r^{-1}e_\emptyset\ \in\Q^{F_r}.
\]
Then $V_r\sigma_r=e_\emptyset$, that is,
\begin{equation}\label{eq:sigma}
  \sum_{X\in F_r}\sigma_r(X)\,\chi_I(X)=\ind{I=\emptyset}\qquad\text{for all }I\subseteq[b]\text{ with }|I|\le d,
\end{equation}
and by Cramer's rule every value $\sigma_r(X)$ is an integer divided by $\Delta_r$.
We think of $\sigma_r$ as a signed measure on the fiber $F_r$.
Every polynomial $P$ of degree at most $d$ on $\zo^b$ is a combination of the characters $\chi_I$, $|I|\le d$, and the coefficient of $\chi_\emptyset$ is the average of $P$ over the cube.
So~\eqref{eq:sigma} says that $\sigma_r$ has total mass $1$ and that it cannot be distinguished from the uniform distribution on the whole cube by polynomials of degree at most $d$:
\begin{equation}\label{eq:sigma-exp}
  \sum_{X\in F_r}\sigma_r(X)\,P(X)=2^{-b}\sum_{X\in\zo^b}P(X)\qquad\text{whenever }\deg P\le d .
\end{equation}

\subsection{Step 3: from a congruence to an integer equation}\label{sec:correlation-lift}

We write the points of $\zo^s$ as pairs $(X,Y)$ with $X,Y\in\zo^b$.
For the weights $\theta=(\omega_1,\dots,\omega_b,-M,\dots,-M)$ we have
\begin{equation}\label{eq:z-XY}
  z(X,Y)=\sum_{i}\omega_i(1-2X_i)-M\sum_{i}(1-2Y_i)=c_0-2\bigl(\omega\cdot X-M|Y|\bigr),
  \qquad c_0:=\sum_i\omega_i-bM .
\end{equation}
Let $r\in\{0,\dots,M-1\}$ and $X\in F_r$.
Then $\omega\cdot X-r$ is a multiple of $M$ that is larger than $-M$ and smaller than $bM$, so
\[
  t_r(X):=\frac{\omega\cdot X-r}{M}\in\{0,1,\dots,b-1\}.
\]
We spread the mass of $X$ uniformly over the strings $Y$ of Hamming weight $t_r(X)$:
\[
  \nu_r(X,Y)=
  \begin{cases}
    \sigma_r(X)\big/\binom{b}{t_r(X)} & \text{if $X\in F_r$ and $|Y|=t_r(X)$,}\\
    0 & \text{otherwise.}
  \end{cases}
\]
This is a signed measure on $\zo^s$ of total mass $\sum_X\sigma_r(X)=1$.
On its support $\omega\cdot X-M|Y|=r$, so by~\eqref{eq:z-XY}
\begin{equation}\label{eq:z-level}
  z(q)=c_0-2r\qquad\text{for every $q$ in the support of }\nu_r .
\end{equation}

\begin{lemma}\label{lem:fiber-polynomial}
For every $Q\colon\zo^s\to\Q$ of degree at most $d$ there is a polynomial $h_Q\in\Q[r]$ of degree at most $d$ such that
\[
  \sum_{q\in\zo^s}\nu_r(q)\,Q(q)=h_Q(r)\qquad\text{for all }r\in\{0,\dots,M-1\}.
\]
\end{lemma}

\begin{proof}
By linearity we may assume that $Q(X,Y)=X^AY^B$ is a monomial, where $X^A=\prod_{i\in A}X_i$, $Y^B=\prod_{i\in B}Y_i$ and $|A|+|B|\le d$.
Let $k=|B|$.
If $Y$ is uniform among the strings of Hamming weight $t$, the probability that $Y_i=1$ for all $i\in B$ is $\binom{b-k}{t-k}/\binom bt=\binom tk/\binom bk$, where $\binom tk=t(t-1)\cdots(t-k+1)/k!$.
Therefore
\begin{equation}\label{eq:fiber-monomial}
  \sum_{q}\nu_r(q)\,Q(q)=\binom bk^{-1}\sum_{X\in F_r}\sigma_r(X)\,X^A\binom{(\omega\cdot X-r)/M}{k}.
\end{equation}
The binomial coefficient on the right is a polynomial of total degree $k$ in the two quantities $\omega\cdot X$ and $r$.
Hence we can write
\[
  X^A\binom{(\omega\cdot X-r)/M}{k}=\sum_{l=0}^{k}r^{l}\,P_l(X),
\]
where $P_l$ is a polynomial in $X$ of degree at most $|A|+k-l\le d$ that does not depend on $r$.
By~\eqref{eq:sigma-exp}, the right-hand side of~\eqref{eq:fiber-monomial} equals $\binom bk^{-1}\sum_{l}r^{l}\cdot2^{-b}\sum_{X\in\zo^b}P_l(X)$, a polynomial of degree at most $k\le d$ in $r$ whose coefficients do not depend on $r$.
\end{proof}

\subsection{Step 4: a finite difference across the level sets}\label{sec:correlation-difference}

\begin{proof}[Proof of Proposition~\ref{prop:rational-tables}]
Let $0\le D<M$ and define
\[
  \mu_D=\frac{1}{(-2)^{D}\,D!}\sum_{r=0}^{D}(-1)^{D-r}\binom Dr\,\nu_r .
\]
We use the following fact about finite differences: if $g\in\Q[r]$ has degree at most $D$ and $g_D$ is its coefficient of $r^D$, then $\sum_{r=0}^{D}(-1)^{D-r}\binom Dr g(r)=D!\,g_D$.

Let $Q$ have degree at most $d$ and let $e\ge0$.
By~\eqref{eq:z-level} and Lemma~\ref{lem:fiber-polynomial},
\[
  \sum_{q}\nu_r(q)\,Q(q)\,z(q)^{e}=(c_0-2r)^{e}\,h_Q(r)=:g(r),
\]
a polynomial of degree at most $e+d$ in $r$.
If $e\le D-d-1$, its degree is less than $D$, and the fact gives $\sum_q\mu_D(q)Q(q)z(q)^e=0$; this is (b).
For $Q=1$ and $e=D$ we have $h_Q=1$ and $g(r)=(c_0-2r)^D$, whose leading coefficient is $(-2)^D$, so the fact gives $\sum_q\mu_D(q)z(q)^D=1$; this is (a).

For (c), recall that $\sigma_r(X)\in\Delta_r^{-1}\Z$.
Hence $\nu_r(q)$ is an integer divided by $\Delta_r\binom{b}{t}$ for some $t$, and $\binom bt$ divides $b!$.
The bound~\eqref{eq:Delta-bound} was shown at the end of Step~1.
\end{proof}

\subsection{Reduction modulo a prime}\label{sec:correlation-prime}

We need an elementary bound on the number of primes.

\begin{lemma}\label{lem:primes}
For every $n\ge1$ there are at least $2^n/(2n)$ primes not exceeding $2^n$.
\end{lemma}

\begin{proof}
Let $X=2^n$ and $k=X/2$.
The binomial coefficient $\binom{2k}{k}=\prod_{i=1}^{k}\frac{k+i}{i}$ is at least $2^k$.
By Legendre's formula, the exponent of a prime $q$ in $\binom{2k}{k}$ is $\sum_{j\ge1}\bigl(\lfloor2k/q^j\rfloor-2\lfloor k/q^j\rfloor\bigr)$; every summand is $0$ or $1$, and the summands with $q^j>2k$ vanish.
Hence $\binom{2k}{k}$ divides the product of the largest powers $q^j\le X$ over the primes $q\le X$, which is at most $X^{N_0}$, where $N_0$ is the number of primes up to $X$.
Thus $2^{X/2}\le X^{N_0}$, that is, $N_0\ge X/(2\log X)$.
\end{proof}

\begin{proof}[Proof of the correlation lemma (Lemma~\ref{lem:correlation})]
Let $n\ge16$.
For every admissible $s$ let $b=s/2$.
Then $b\ge\tst/2\ge64$ and $d(s)=\lfloor s/128\rfloor=\lfloor b/64\rfloor$, so Proposition~\ref{prop:rational-tables} applies; let $\theta^{(s)}$ and $\Delta^{(s)}_r$ be the weights and the integers that it provides, and let $M_s=2^{d(s)+1}$.

Call a prime \emph{bad} if it divides $\Delta^{(s)}_r$ for some admissible $s$ and some $r<M_s$.
An integer of absolute value $\Delta\ge1$ has at most $\log\Delta$ prime divisors, so by~\eqref{eq:Delta-bound} the number of bad primes is at most $\sum_{s}2^{s/2}<2^{n/2+1}$, where the sum is over the even $s\le n$.
By Lemma~\ref{lem:primes}, the number of primes $p$ with $4n<p\le2^n$ is at least $2^n/(2n)-4n$, which exceeds $2^{n/2+1}$ for $n\ge16$.
Hence there is a prime $p$ with $4n<p\le2^n$ that is not bad.
We fix such a prime.

Let $s$ be admissible, $d=d(s)$, $0\le m\le3n$ and $D=m+2d$.
By~\eqref{eq:admissible}, $D<4n\le M_s$, so Proposition~\ref{prop:rational-tables} provides a measure $\mu_D\colon\zo^s\to\Q$.
The denominators of its weights divide $2^D\cdot D!\cdot b!\cdot\prod_{r\le D}\Delta^{(s)}_r$.
This number is not divisible by $p$: indeed $p$ is odd, $p>4n>D$, $p>b$, and $p$ is not bad.
So the weights of $\mu_D$ lie in the ring $\Z_{(p)}$ of rationals whose denominator is prime to $p$, and we let $\mu_{s,m}(q)\in\Fp$ be the residue of $\mu_D(q)$ modulo $p$.
The identities (a) and (b) of the proposition, the latter for the monomials $Q(q)=\prod_{\ell\in A}q_\ell$ with $|A|\le d$, are identities in $\Z_{(p)}$, so they remain true modulo $p$.
This gives~\eqref{eq:M1}, and it gives~\eqref{eq:M2} for monomials; the general case of~\eqref{eq:M2} follows, since every $Q\colon\zo^s\to\Fp$ of degree at most $d$ is an $\Fp$-linear combination of these monomials.
\end{proof}

\begin{remark}\label{rem:correlation-explicit}
The proof gives slightly more than the \hyperref[lem:correlation]{correlation lemma} states.
\begin{itemize}
\item Once the coefficients of $z$ are fixed, the measures are explicit. Each $\mu_{s,m}$ is the reduction modulo $p$ of the measure
\[
  \mu_D=\frac{1}{(-2)^DD!}\sum_{r=0}^{D}(-1)^{D-r}\binom Dr\nu_r ,\qquad D=m+2d .
\]
\item Every prime $p>4n$ outside a set of fewer than $2^{n/2+1}$ bad primes can be used. Since $p\le2^n$, a field element has $w\le n$ bits.
\item The only non-constructive step is the choice of the weights $\omega$ in Lemma~\ref{lem:frobenius}, by an averaging argument. In Section~\ref{sec:time} we show how to find the coefficients of $z$, a prime and the measures deterministically in time $2^{O(n)}$.
\end{itemize}
\end{remark}

\begin{remark}\label{rem:correlation-necessary}
The form $z$ must take more than $D-d$ distinct values on the cube: if it takes only $V$ values, then $z^D$ is a linear combination of $1,z,\dots,z^{V-1}$, which is incompatible with \eqref{eq:M1} and \eqref{eq:M2} when $V\le D-d$.
In the protocol $D$ can be as large as $3n$, whereas the cube has only $s$ coordinates, so the weights must have $\Omega(\log(n/s))$ bits.
In our construction they have $d+1=\Theta(s)$ bits.
This is the reason for the condition $D<2^{d+1}$ and for the choice of the threshold $\tst=\Theta(\log n)$ in Section~\ref{sec:protocol-params}.
\end{remark}

\section{Applications}\label{sec:app}

The decoding identity in Theorem~\ref{thm:structure} gives PIR, locally decodable codes and distributed point functions. Its characteristic-two counterpart gives exact binary decoding and XOR point functions. The last two subsections apply the PSM theorem as a black box.

\subsection{Private information retrieval}\label{sec:app-pir}

For an $N$-bit database, let $n=\max\{16,\lceil\log N\rceil\}$ and identify the database, padded with zeros, with a function $f\colon\zo^n\to\zo$.
We use $K=\Fp$, $w=\lceil\log p\rceil$, $\Omega=\zo^n\times K^L$, and the maps $\tau(x,\rho)=(u,v)$, $a_f$, $c_f$ and $\chi$ of Theorem~\ref{thm:structure}.
The prime $p$ is public and depends only on $n$. Online time bounds that involve sampling odd-field elements are in expectation when using independent fair bits.

In a one-round $k$-server PIR protocol~\cite{CGKS98} a client holding an index $x$ sends one query to each of $k$ non-communicating servers holding $f$ and computes $f(x)$ from their answers.
Privacy means that the distribution of each single query does not depend on~$x$.

The idea is to let the \emph{client} play the role of the players of the PSM protocol and to split the roles of the referee between the servers.
In the protocol of Section~\ref{sec:protocol} the function is public and the input is hidden from the referee; in PIR the function is the database and the input is the index, which must be hidden from each server.
By the decoding identity~\eqref{eq:decoding}, $f(x)$ can be computed from $a_f(\tau)$, which depends only on the prefix, from $c_f(\rho)$, which depends only on the seed, and from $u$, which the client knows.
The prefix alone is uniformly distributed, and so is the seed alone.

\begin{theorem}\label{thm:app-pir}
For every $N$ there is a one-round two-server PIR protocol for databases of $N$ bits with perfect correctness, perfect privacy and total communication $2^{O((\log\log N)^2)}$.
The answers are linear in the database, the servers run in time $N^{O(1)}$, and the client's expected online time is $2^{O((\log\log N)^2)}$.
\end{theorem}

\begin{proof}
The client samples a uniform seed $\rho\in\Omega$ and sends $\tau=\tau(x,\rho)$ to the first server and $\rho$ to the second.
The servers answer with $a_f(\tau)\in K$ and $c_f(\rho)\in K^{\cT}$, and the client outputs $a_f(\tau)+\ip{c_f(\rho)}{\chi(u)}$, which is $f(x)$ by~\eqref{eq:decoding}.
The second query is uniform, and so is the first by Theorem~\ref{thm:structure}(ii).
The communication is $2(n+Lw)+(1+|\cT|)w=2^{O((\log\log N)^2)}$ bits by (iv).
The answers are linear by (iii) and the server time follows from (v).
The client generates the prefix in stage order by~\eqref{eq:words} and evaluates a dot product of length $|\cT|$.
\end{proof}

Dvir and Gopi's two-server protocol uses $2^{O(\sqrt{\log N\log\log N})}$ bits~\cite{DvirGopi16}.
The bound of Theorem~\ref{thm:app-pir} is $(\log N)^{O(\log\log N)}$, which is quasi-polynomial in the length $\log N$ of the index; every two-server protocol needs at least $(6-o(1))\log N$ bits~\cite{Lee26}, which improves the constant~$5$ of~\cite{WdW05}.
We do not know how to use additional servers to improve our bound, and for a large number of servers earlier protocols are better: with $\Theta(\log N)$ servers the protocol of~\cite{CGKS98} has communication $(\log N)^{O(1)}$.

Local decoding and point functions use a variant with one field element per answer.

\begin{corollary}\label{cor:app-3pir}
There is a one-round three-server PIR protocol with perfect correctness and privacy and with queries of $2^{O((\log\log N)^2)}$ bits, in which every answer is a single element of $K$ that is linear in the database, and the client outputs the sum of the three answers.
\end{corollary}

\begin{proof}
The client samples uniform $\rho\in\Omega$ and $h\in K^{\cT}$ and sends $\tau(x,\rho)$, $(\rho,h)$ and $(\rho,h+\chi(u))$.
The answers are $a_f(\tau)$, $-\ip{c_f(\rho)}{h}$ and $\ip{c_f(\rho)}{h+\chi(u)}$; they sum to $f(x)$ by~\eqref{eq:decoding}.
For every fixed $\rho$ the vector $h+\chi(u)$ is uniform, so each query is uniform.
\end{proof}

\subsection{Locally decodable codes}\label{sec:app-ldc}

A code $C\colon\zo^N\to\Sigma^{N'}$ is a $q$-query locally decodable code~\cite{KatzTrevisan00} if there is a randomized decoder that, given $x$ and oracle access to a word $Y\in\Sigma^{N'}$, reads at most $q$ symbols of $Y$ and outputs $f(x)$ with probability at least $\tfrac12+\epsilon$ whenever $Y$ differs from $C(f)$ in at most $\delta N'$ positions; here $\epsilon,\delta>0$ are constants.
Tabulating the answers of a PIR protocol gives such a code~\cite{KatzTrevisan00,GKST06}; see also \cite[Section~1.2]{DvirGopi16}.
The following standard fact takes care of the corruptions.

\begin{lemma}[Katz and Trevisan~\cite{KatzTrevisan00}]\label{lem:app-smooth}
Suppose that the $N'$ positions of a code are partitioned into $q$ blocks of equal size, and that the decoder reads one position in each block, each uniformly distributed in its block.
If the decoder is correct with probability at least $\kappa$ on $C(f)$, then it is correct with probability at least $\kappa-q\delta$ on every word that differs from $C(f)$ in at most $\delta N'$ positions.
\end{lemma}

\begin{proof}
If the $i$th block contains $\delta_iN'$ corrupted positions, the $i$th query hits one of them with probability $q\delta_i$, and $\sum_i\delta_i\le\delta$. By a union bound the probability of reading a corrupted position is at most $q\delta$. The decoder can lose success only on runs that read such a position.
\end{proof}

\begin{theorem}\label{thm:app-ldc}
For every $N$ there are codes for messages of $N$ bits with block length $N'\le 2^{2^{O((\log\log N)^2)}}$ and with non-adaptive decoders as follows, where $\delta$ is the fraction of corrupted positions.
\begin{enumerate}[label=\textup{(\alph*)}]
\item Two queries, an alphabet of size $2^{2^{O((\log\log N)^2)}}$, success probability at least $1-2\delta$.
\item Three queries, alphabet $\Fp$ with $p=O(N)$, success probability at least $1-3\delta$.
\item Three queries, binary alphabet, success probability at least $\tfrac34-\tfrac{3}{4p^2}-3\delta$.
\end{enumerate}
Each symbol of a codeword is computable in time $N^{O(1)}$, and the decoders run in expected online time $2^{O((\log\log N)^2)}$.
\end{theorem}

\begin{proof}
(a) The codeword of $f$ consists of the two tables $(a_f(\tau))_{\tau\in\Omega}$ and $(c_f(\rho))_{\rho\in\Omega}$ over the alphabet $K^{\cT}$ (we pad $a_f(\tau)$ with zeros).
The decoder samples $\rho$ and reads the first table at $\tau(x,\rho)$ and the second at $\rho$, as the client of Theorem~\ref{thm:app-pir}.
It is always correct on $C(f)$, so Lemma~\ref{lem:app-smooth} applies with $\kappa=1$.

(b) Similarly, we tabulate the three answers of Corollary~\ref{cor:app-3pir}.
The codeword consists of three tables indexed by $\Omega\times K^{\cT}$, with entries $a_f(\tau)$ at $(\tau,h)$, $-\ip{c_f(\rho)}{h}$ at $(\rho,h)$, and $\ip{c_f(\rho)}{h}$ at $(\rho,h)$.
The decoder samples $\rho,h,h'$ and reads them at $(\tau(x,\rho),h')$, $(\rho,h)$ and $(\rho,h+\chi(u))$.
The block lengths in (a) and (b) are $2|\Omega|$ and $3|\Omega|\,p^{|\cT|}$.
If the reconstructed field element in (a) or (b) is outside $\{0,1\}$, the decoder returns $0$.

(c) We use a centered version of the three-share parity test studied by Maji et al.~\cite[Section~6]{EC:MNPSW21} in the context of leakage from secret shares.
For $g\in\Fp$ let $\cen(g)\in\{-\tfrac{p-1}2,\dots,\tfrac{p-1}2\}$ be its centered representative, and let $\parbit(g)\in\zo$ be the parity of the integer $\cen(g)$.
Replace every symbol $g$ of the code in (b) by the $p$ bits $\parbit(g+r)$, $r\in\Fp$.
The decoder picks $r_1,r_2\in\Fp$ uniformly, sets $r_3=-r_1-r_2$, reads in the $i$th block the bit $\parbit(g_i+r_i)$, where $g_1,g_2,g_3$ are the symbols read by the decoder of (b), and outputs the XOR of the three bits.
Every query is still uniform in its block.

Fix the three uncorrupted symbols $g_1,g_2,g_3$ read in part~(b) and let $a=f(x)$. The shifted values $g_i+r_i$ sum to $a$ over $\Fp$, and the first two are independent and uniform.
The integer $\sum_i\cen(g_i+r_i)$ is congruent to $a$ modulo $p$ and smaller than $3p/2$ in absolute value, so it is $a$ or $a\pm p$; as $p$ is odd, the decoder is correct exactly in the first case.
Write $p=2m+1$. The sum $t$ of the first two centered representatives has multiplicity $p-|t|$ for $-2m\le t\le2m$.
The decoder is correct exactly when the third centered representative equals $a-t$, that is, when $a-m\le t\le a+m$.
Summing the multiplicities outside this interval gives $m(m+1)$ errors for $a=0$ and $m(m+1)+1$ for $a=1$, out of $p^2$ pairs.
Thus the decoder succeeds with probability at least $\tfrac34-\tfrac3{4p^2}$ on an uncorrupted codeword, and Lemma~\ref{lem:app-smooth} gives the claimed bound for corrupted words.

The stated lengths and times follow from Theorem~\ref{thm:structure}(iv)--(v). Part (c) multiplies the length in (b) by $p$. Each decoder only generates queries and combines the symbols it reads.
\end{proof}

For two queries, Dvir and Gopi bound $\log N'$ and $\log|\Sigma|$ by $2^{O(\sqrt{\log N\log\log N})}$~\cite{DvirGopi16}.
Efremenko's binary three-query code has the same prior bound on $\log N'$ and decodes exactly on uncorrupted codewords~\cite[Section~4]{Efremenko12}.
Our shorter binary code has a clean-word error of about $1/4$. Theorem~\ref{thm:app-ldc2} gives exact clean decoding with three binary queries at a larger length.

\subsection{Symmetric private information retrieval}\label{sec:app-spir}

In symmetric PIR~\cite{GIKM00} the servers additionally share a random string that is unknown to the client, and the protocol must also protect the database: whatever queries a (possibly dishonest) client sends, the answers reveal at most one bit of $f$.
Formally, for every pair of queries the joint distribution of the answers can be sampled from the queries and a single value $f(x^\ast)$.

\begin{theorem}\label{thm:app-spir}
For every $N$ there is a one-round two-server symmetric PIR protocol with perfect correctness, perfect privacy of the client, and perfect privacy of the database for arbitrary simultaneous client queries.
Its communication and the length of the shared random string are $2^{O((\log\log N)^2)}$.
\end{theorem}

\begin{proof}
For a seed $\rho$ and $u\in\zo^n$ let $v(\rho,u)\in K^L$ be the vector of the honest words~\eqref{eq:words}.
For every $\lambda\in K^L$, its inner product with the honest words is
\begin{equation}\label{eq:app-check}
  \bigl\langle\lambda,v(\rho,u)\bigr\rangle
  =\sum_{(i,\gamma)}\lambda_{i,\gamma}\beta_{i,\gamma}+\sum_{i\in[n]}\chi_{\{i\}}(u)\sum_{\gamma}\lambda_{i,\gamma}\gamma(\rho)
  =\ip{m_\lambda(\rho)}{\chi(u)},
\end{equation}
where the sums are over the indices of all words and $m_\lambda(\rho)\in K^{\cT}$ is supported on the coordinates $\emptyset$ and $\{i\}$, $i\in[n]$.

The servers share uniform $\lambda\in K^L$ and $\pi\in K^{\cT}$.
The client behaves as in Theorem~\ref{thm:app-pir}.
On queries $\tau=(u,v)$ and $\rho$ the servers answer
\[
  A_1=a_f(\tau)+\langle\lambda,v\rangle-\ip{\pi}{\chi(u)}
  \qquad\text{and}\qquad
  A_2=c_f(\rho)-m_\lambda(\rho)+\pi,
\]
and the client outputs $Z=A_1+\ip{A_2}{\chi(u)}$.
By~\eqref{eq:app-check},
\begin{equation}\label{eq:app-spir}
  Z=a_f(\tau)+\ip{c_f(\rho)}{\chi(u)}+\bigl\langle\lambda,\,v-v(\rho,u)\bigr\rangle .
\end{equation}
For an honest client $v=v(\rho,u)$ and hence $Z=f(x)$.
The queries are those of Theorem~\ref{thm:app-pir}, so the client's privacy is preserved.

Now fix arbitrary queries $\tau=(u,v)$ and $\rho=(\alpha,\beta)$ in $\Omega$ (a malformed query is replaced by a fixed element of $\Omega$).
The pair $(A_1,A_2)$ and the pair $(Z,A_2)$ determine each other.
Since $\pi$ is uniform and independent of $\lambda$, the answer $A_2$ is uniform and independent of $\lambda$.
If $v=v(\rho,u)$, then $\tau=\tau(x^\ast,\rho)$ for $x^\ast=u\oplus\alpha$, and $Z=f(x^\ast)$ by~\eqref{eq:app-spir} and~\eqref{eq:decoding}.
Otherwise $\langle\lambda,v-v(\rho,u)\rangle$ is uniform in $K$ and independent of $A_2$, and so is $Z$.
Thus a simulator needs one database bit for a consistent query at a genuine address. For inconsistent queries or a consistent query at a padded address, it needs no database bit.
Communication is the same as in Theorem~\ref{thm:app-pir}, and the shared randomness uses at most $(L+|\cT|)w$ bits to represent.
\end{proof}

Gertner et al.~\cite[Theorem~5]{GIKM00} give a one-round two-server protocol that protects against dishonest clients, with communication and shared randomness both $O(N^{1/3})$.

\subsection{Distributed point functions}\label{sec:app-dpf}

Let $G$ be a finite abelian group, and for $x\in\zo^n$ and $\eta\in G$ let $e_{x,\eta}\colon\zo^n\to G$ be the point function with $e_{x,\eta}(x)=\eta$ and $e_{x,\eta}(y)=0$ for $y\ne x$.
A (perfectly secure) three-server distributed point function~\cite{GilboaIshai14,BGIK22} consists of a randomized algorithm $\Gen(x,\eta)$ producing keys $k_1,k_2,k_3$ and of deterministic algorithms $\Eval_1,\Eval_2,\Eval_3$ such that $\sum_{i}\Eval_i(k_i,y)=e_{x,\eta}(y)$ for all $y$, and such that the distribution of each single key does not depend on $(x,\eta)$.

\begin{theorem}\label{thm:app-dpf}
For every $N=2^n$ there is a perfectly secure three-server distributed point function for point functions $\zo^n\to\Fp$, where $p$ is the prime selected for the PIR instance on $2^{n+1}$ addresses, with keys of $2^{O((\log\log N)^2)}$ bits.
Given the public prime, $\Gen$ runs in expected time polynomial in the key length and each $\Eval_i$ runs in time $N^{O(1)}$.
\end{theorem}

\begin{proof}
As observed in~\cite[Section~1.2]{BGIK22}, a PIR protocol in which every answer is a group element that is linear in the database, and in which the client adds the answers, gives a distributed point function for $\eta=1$: the keys are the queries for the index $x$, and $\Eval_i(k_i,y)$ is the answer of the $i$th server on the database $e_{y,1}$.
The answers sum to $e_{y,1}(x)=e_{x,1}(y)$.
We apply this to Corollary~\ref{cor:app-3pir}.

To hide $\eta$ we use the protocol for $n+1$ input bits: we identify $\zo^n$ with the addresses whose $(n+1)$st bit is $0$ and fix an address $x_\perp$ whose $(n+1)$st bit is $1$. Any further padding fixes the remaining address bits to $0$.
For a bit $\eta'$, generate the queries for $x$ if $\eta'=1$ and for $x_\perp$ if $\eta'=0$. On $\zo^n$ the resulting keys evaluate to shares of $e_{x,\eta'}$.
For each server, its query has the same distribution at every address, so its key has the same distribution for every $x$ and $\eta'$.
For general $\eta\in\Fp$ we use $w$ independent instances, one for each binary digit of $\eta$, and add the outputs with weights $1,2,\dots,2^{w-1}$.
Independence across digits preserves privacy for each server's full key. Its size is at most $w$ times the query size in Corollary~\ref{cor:app-3pir}.
Key generation has the cost of producing those queries, and evaluation uses $w$ calls to the PIR reply maps on a unit database of size $2^{n+1}$.
\end{proof}

The prime in Theorem~\ref{thm:app-dpf} can grow with $N$. For every prime $p$, the perfectly secure Reed--Muller construction in~\cite[Theorem~4]{BGIK22} gives three-server keys of $O(\sqrt{N}\log p)$ bits. The statistical construction in~\cite[Theorem~2]{BGIK22} has a key-size exponent that depends on $p$.

For binary outputs and security parameter $\lambda$, the scheme of Boyle et al.~\cite[Theorem~9 and Figure~2]{BGIK22} evaluates a key at one point in time $\lambda\,2^{O(\sqrt{\log N\log\log N})}$, which is $N^{o(1)}$ whenever $\lambda=N^{o(1)}$. Our binary construction (Theorem~\ref{thm:app-xordpf}) gives perfect privacy and asymptotically shorter keys, but evaluation-time bound is $N^{O(1)}$ per point.

\subsection{Exact binary decoding and XOR point functions}\label{sec:app-char2}

Appendix~\ref{app:char2} proves the following characteristic-two version of the decoding identity.

\begin{theorem}[Binary decoding identity]\label{thm:char2-identity}
For every $n\ge1$ there are integers $L_2\le2^{O(\log^3(n+2))}$ and $b_2\le2^{O(\log^2(n+2))}$, a vector $\mathbf m(u)\in\F_2^{b_2}$ of monomials in $u\in\zo^n$, and a map $\tau_2\colon\zo^n\times\zo^{L_2}\to\zo^{L_2}$ with the following properties.
For every $f\colon\zo^n\to\F_2$ there are maps $P_f\colon\zo^{L_2}\to\F_2$ and $c_f\colon\zo^{L_2}\to\F_2^{b_2}$ such that
\begin{enumerate}[label=\textup{(\roman*)}]
\item $f(x)=P_f\bigl(\tau_2(x,r)\bigr)+\ip{c_f(r)}{\mathbf m(x\oplus\alpha)}$ for all $x\in\zo^n$ and $r\in\zo^{L_2}$, where $\alpha\in\zo^n$ consists of the first $n$ bits of $r$, and the first $n$ bits of $\tau_2(x,r)$ are $x\oplus\alpha$;
\item for every $x$, the map $r\mapsto\tau_2(x,r)$ is a bijection of $\zo^{L_2}$;
\item $P_f(\tau)$ and $c_f(r)$ are $\F_2$-linear in $f$;
\item given the truth table of $f$, the values $P_f(\tau)$ and $c_f(r)$ can be computed in time $2^{O(n)}$, and $\tau_2(x,r)$ can be computed in time polynomial in $L_2$.
\end{enumerate}
\end{theorem}

For a database $f$ on $2^n$ addresses and a target $x$, choose independent uniform $r\in\zo^{L_2}$ and $h\in\F_2^{b_2}$, and put $u=x\oplus\alpha$.
The three queries are
\[
  (\tau_2(x,r),h),\qquad (r,h),\qquad (r,h+\mathbf m(u)).
\]
Each query is uniform on $\zo^{L_2}\times\F_2^{b_2}$. This follows from the prefix bijection for the first and from uniformity of $h$ conditional on $r$ for the other two.
The replies are $P_f(\tau_2(x,r))$, $\ip{c_f(r)}{h}$ and $\ip{c_f(r)}{h+\mathbf m(u)}$. Their XOR is $f(x)$ for every $r,h$.

\begin{theorem}\label{thm:app-ldc2}
There is a binary linear code for messages of $N$ bits with $\log N'\le 2^{O((\log\log N)^3)}$ and a non-adaptive three-query decoder. The decoder is exact on uncorrupted codewords and succeeds with probability at least $1-3\delta$ when a $\delta$ fraction of the positions is corrupted.
\end{theorem}

\begin{proof}
Tabulate the three reply bits in three equal blocks, padding the message with zeros to a power of two. Each decoder query is uniform in its block, so Lemma~\ref{lem:app-smooth} gives the claimed success probability.
The code is linear by Theorem~\ref{thm:char2-identity}(iii), and $\log N'=\log 3+L_2+b_2$. Each codeword bit can be computed in time $N^{O(1)}$ by (iv).
\end{proof}

\begin{theorem}\label{thm:app-xordpf}
There is a perfectly secure three-server DPF on a domain of size $N=2^n$ with output group $\F_2$ and keys of $2^{O((\log\log N)^3)}$ bits. Key generation takes $2^{O((\log\log N)^3)}$ time, and evaluating one key at one point takes $N^{O(1)}$ time.
\end{theorem}

\begin{proof}
Use the three queries above on $n+1$ address bits as the keys. The target is $(x,0)$ for payload $1$ and a fixed address with last bit $1$ for payload $0$.
To evaluate a key at $y$, compute the corresponding reply on the database with a single one at $(y,0)$.
The replies XOR to the required point-function value, and the marginal uniformity of each query hides both the address and the payload.
The sizes and times follow from Theorem~\ref{thm:char2-identity}.
\end{proof}

Theorem~\ref{thm:app-xordpf} gives the perfect privacy and subpolynomial key size asked for in~\cite[Section~5]{BGIK22} for the output group $\F_2$. Its point-evaluation bound is polynomial in the domain size.

\subsection{Black-box consequences of the main theorem}\label{sec:app-blackbox}

Here $n$ denotes the input length for one party.

\paragraph{Players with longer inputs.}
In the general PSM model, $k$ players hold inputs of $n$ bits each.

\begin{corollary}\label{cor:app-psm}
For all $k,n\ge1$, every function $g\colon(\zo^n)^k\to\zo$ has a perfectly correct and perfectly private $k$-party PSM protocol with communication and randomness $2^{O(\log^2(kn))}$.
\end{corollary}

\begin{proof}
Apply Theorem~\ref{thm:main} to $g$ on $kn$ bits. Each real player sends the messages of the $n$ single-bit players assigned to her input. The referee splits the messages and uses the original decoder. The transcript is a fixed regrouping of the original transcript, so privacy and both resource bounds carry over.
\end{proof}

For two players the best previous bound was $O(2^{n/2})$~\cite{beimel2014cryptographic}, and for $k$ players it was $O(k^3\cdot2^{kn/2})$~\cite{BeimelKN18}, with improvements for some values of $k$ in~\cite{assouline2021multi}.
Thus the communication becomes quasi-polynomial in the total input length, for every number of players.
The best lower bounds are $3n-O(\log n)$ for two players~\cite{FKN,AHMS20} and $\Omega(k^2n/\log(kn))$ for $k=\omega(\log n)$ players~\cite{DBLP:conf/citc/BallR22}.

\paragraph{Conditional disclosure of secrets.}
In a protocol for conditional disclosure of secrets (CDS)~\cite{GIKM00} for a predicate $g\colon\zo^n\times\zo^n\to\zo$, Alice holds $x$, Bob holds $y$, they share randomness, Alice also holds a secret bit, and each of them sends one message to a referee who knows $x$ and $y$.
The referee must learn the secret if $g(x,y)=1$ and nothing about it if $g(x,y)=0$.

\begin{corollary}\label{cor:app-cds}
Every predicate $g\colon\zo^n\times\zo^n\to\zo$ has a perfectly correct and perfectly private CDS protocol with communication and randomness $2^{O(\log^2n)}$.
\end{corollary}

\begin{proof}
For a secret bit $s$, use Corollary~\ref{cor:app-psm} with Alice holding $(x,s)$ and Bob holding $y$ (padded by one bit) to compute $s\wedge g(x,y)$~\cite{GIKM00}.
When $g(x,y)=1$ the PSM decoder recovers $s$. When $g(x,y)=0$ the PSM transcript has the same law for both secrets.
\end{proof}

The corresponding previous bound is $2^{O(\sqrt{n\log n})}$~\cite{LVW17}.

\subsection{Symmetric functions}\label{sec:app-symmetric}

A function $f\colon\zo^n\to\zo$ is symmetric if $f(x)=F(|x|)$ for some $F\colon\{0,\dots,n\}\to\zo$, where $|x|$ is the Hamming weight of $x$.

\begin{theorem}\label{thm:app-symmetric}
Every symmetric function $f\colon\zo^n\to\zo$ has a perfectly correct and perfectly private PSM protocol in which each player holds one bit, with total communication $n\cdot2^{O((\log\log n)^2)}$.
\end{theorem}

\begin{proof}
We use the composition of~\cite[Section~6.1]{BCPP26} with Theorem~\ref{thm:main} as the outer protocol.
Let $q_1<\dots<q_k$ be the first $k$ primes, with $k$ minimal such that $q_1\cdots q_k>n$; then $q_k=O(\log n)$ by Chebyshev's estimate $\sum_{p\le z}\log p=\Theta(z)$.
By the Chinese remainder theorem the weight $|x|$ is determined by the residues $|x|\bmod q_i$.
Writing each residue in binary gives a string of $n'=\sum_i\lceil\log q_i\rceil\le 2\log(q_1\cdots q_k)\le2\log(nq_k)=O(\log n)$ bits, and $f(x)=F'(\text{this string})$ for a suitable function $F'\colon\zo^{n'}\to\zo$.

Let $\Pi$ be the protocol of Theorem~\ref{thm:main} for $F'$, with $n'$ virtual players and messages of $2^{O(\log^2n')}$ bits in total.
The real players sample the randomness of $\Pi$.
Every bit of a message of a virtual player is determined by this randomness and by one bit of some residue $|x|\bmod q_i$; hence it equals $b(\sum_jx_j\bmod q_i)$ for a table $b\colon\Z_{q_i}\to\zo$ that all real players know.
By Lemma~\ref{lem:lookup} with $A=\Z_{q}$ and $V=\Z_2$, $n$ players who hold bits $x_1,\dots,x_n$ and know a table $b\colon\Z_q\to\zo$ can reveal $b(\sum_jx_j\bmod q)$, and nothing else, to the referee with at most $n\lceil\log q\rceil+nq$ bits of communication.
The real players use an independent instance of this subprotocol for every message bit of $\Pi$, and the referee applies the decoder of $\Pi$.

Condition on the input and the outer coins of $\Pi$. The lookup instances use independent fresh coins, and Lemma~\ref{lem:lookup}(b) simulates each lookup transcript from the corresponding outer message bit.
A simulator given $f(x)$ can first sample the outer transcript using PSM privacy and then run these lookup simulators independently.
The communication is $O(n\log n)\cdot2^{O(\log^2n')}=n\cdot2^{O((\log\log n)^2)}$.
\end{proof}

This improves the bounds $O(n^2)$ of~\cite{SESN23,Eriguchi26} and $\tilde O(n^{3/2})$ of~\cite{BCPP26}.
Since $n$ bits are necessary whenever $f$ depends on all its inputs, the bound is tight up to the factor $2^{O((\log\log n)^2)}=n^{o(1)}$; for the majority function, a lower bound of $\Omega(n\log n)$ is known~\cite{BCPP26}.

\section{Running the protocol in time \texorpdfstring{$2^{O(n)}$}{2\textasciicircum O(n)}}\label{sec:time}

In this section we prove Theorem~\ref{thm:structure}(v): given the truth table of $f$, the values $a_f(\tau)$ and $c_f(\rho)$ can be computed in time $2^{O(n)}$, that is, in time polynomial in the size $N=2^n$ of the truth table.
This is the source of all statements about running times in Theorem~\ref{thm:main-formal} and in Section~\ref{sec:app}.
We also show that the public parameters of the protocol can be computed within the same time bound.

A direct implementation, which keeps the residual as a list of monomials, is too slow: one stage replaces a monomial with $m$ labels by a product of up to $m+2d$ sums of $\Theta(sw)$ labels each, and expanding such products creates a number of monomials that is not polynomial in $N$.
We therefore never expand.
We use that the parties only need \emph{values} of the polynomials $C^{(j)}_T$, and that a value at stage $j+1$ is a combination of $2^{O(|T|)}$ values at stage $j$ taken in a slightly larger ring.
This is where it pays off that the polynomials $C^{(j)}_T$ are formal polynomials and that $P_m$ is given by the product formula~\eqref{eq:Pm}.

\subsection{Evaluating the flat extension of all monomials at once}\label{sec:time-eval}

Let $\mathcal{A}$ be a commutative $K$-algebra, and for $z\in K$ and $y\in\mathcal{A}$ let
\[
  \hphi(z,y;\varepsilon)=\sum_{e=0}^{d}(\varphi_ez+\varphi'_ey)\,(y^2-zy)^e\,\varepsilon^e\ \in\mathcal{A}[\varepsilon],
\]
where $\varphi_e,\varphi'_e$ are the coefficients of Lemma~\ref{lem:flat}.
By~\eqref{eq:Ph},
\begin{equation}\label{eq:hom-eps}
  P^{\mathrm h}_m(z;y_1,\dots,y_m)=\sum_{e=0}^{d}z^{2(d-e)}\,[\varepsilon^e]\prod_{k=1}^{m}\hphi(z,y_k;\varepsilon),
\end{equation}
where $[\varepsilon^e]$ denotes the coefficient of $\varepsilon^e$: the variable $\varepsilon$ records the sum $e_1+\dots+e_m$.
Now let $C$ be a polynomial of degree at most $3n$ in the variables $X_\gamma$, $\gamma\in\Lambda_j$, and let $y\in\mathcal{A}^{\Lambda_j}$.
By the definition~\eqref{eq:cP} of $\cP_m$ and by~\eqref{eq:hom-eps},
\begin{equation}\label{eq:eval}
  \cP_m[C](z,y)=\sum_{e=0}^{d}z^{2(d-e)}\,[\zeta^m\varepsilon^e]\;C\Bigl(\bigl(\zeta\,\hphi(z,y_\gamma;\varepsilon)\bigr)_{\gamma\in\Lambda_j}\Bigr),
\end{equation}
where the right-hand side is computed in the ring $\mathcal{A}[\zeta,\varepsilon]/(\zeta^{3n+1},\varepsilon^{d+1})$.
Indeed, both sides are linear in $C$, and for a monomial $C=X_{\gamma_1}\cdots X_{\gamma_{m'}}$ the value on the right is $\zeta^{m'}\prod_k\hphi(z,y_{\gamma_k};\varepsilon)$.
The variable $\zeta$ records the number of labels of a monomial and $\varepsilon$ implements the truncation in the definition of $P_m$.
So \emph{one} value of $C$ in this ring gives $\cP_m[C](z,y)$ for all $m$ simultaneously.

Together with the formulas~\eqref{eq:chat} and~\eqref{eq:update} of Section~\ref{sec:protocol} this gives the following recursion.

\begin{lemma}[One step of the recursion]\label{lem:time-step}
Let $\mathcal{A}$ be a commutative $K$-algebra, $j<R$, $T'\subseteq[n]$, and let $X\in\mathcal{A}^{\Lambda_{j+1}}$ be a point.
Then
\begin{equation}\label{eq:time-step}
\begin{split}
  C^{(j+1)}_{T'}(X)={}&\ind{|T'|<\tst}\,C^{(j)}_{T'}(X)\\
  &-\sum_{(T,J)}2^{-s}\!\!\sum_{\xi,\sigma\in\zo^s}\!\!\chi_{S\setminus J}(\xi)\sum_{e=0}^{d}z_{\xi\sigma}^{2(d-e)}\sum_{m=0}^{3n}\mu_m(\xi\oplus\sigma)\,[\zeta^m\varepsilon^e]\;C^{(j)}_T\bigl(Y^{\xi\sigma}\bigr),
\end{split}
\end{equation}
where the outer sum is over the pairs $(T,J)$ of~\eqref{eq:update}, the parameters $S$, $s$, $d$, $z$, $\mu_m$ belong to $T$, $z_{\xi\sigma}=z(\xi\oplus\sigma)\in K$, and $Y^{\xi\sigma}$ is the point with the coordinates
\[
  Y^{\xi\sigma}_\gamma=\zeta\cdot\hphi\bigl(z_{\xi\sigma},\,z_{\xi\sigma}X_\gamma+B^\sigma_\gamma(X);\,\varepsilon\bigr)\ \in\ \mathcal{A}[\zeta,\varepsilon]/(\zeta^{3n+1},\varepsilon^{d+1}),\qquad\gamma\in\Lambda_j .
\]
\end{lemma}

\begin{proof}
Insert~\eqref{eq:eval} into~\eqref{eq:chat} and the result into~\eqref{eq:update}.
(In the first term, $C^{(j)}_{T'}$ only involves the coordinates of $X$ that belong to $\Lambda_j$.)
\end{proof}

Thus a value of a polynomial of stage $j+1$ in $\mathcal{A}$ is an explicit $K$-linear combination of coefficients of values of polynomials of stage $j$ in an algebra with two more truncated variables: one value of $C^{(j)}_{T'}$ if $T'$ is small, and $4^{s}$ values of $C^{(j)}_T$, one for each pair $(\xi,\sigma)$, for each pair $(T,J)$.

\subsection{Proof of Theorem~\ref{thm:structure}(v)}\label{sec:time-proof}

\begin{lemma}\label{lem:time-value}
Let $\mathcal{A}_0$ be $K$ or $K[\zeta,\varepsilon]/(\zeta^{3n+1},\varepsilon^{d+1})$ with $d\le n$.
Given the Fourier coefficients of $f$ and the public parameters, for every $j\le R$, every $T\subseteq[n]$ and every point $X\in\mathcal{A}_0^{\Lambda_j}$, the value $C^{(j)}_T(X)$ can be computed in time $2^{O(n)}$.
\end{lemma}

\begin{proof}
We unroll the recursion~\eqref{eq:time-step} down to stage $0$, where $C^{(0)}_{U}=\widehat f(U)\prod_{i\in U}(1-2X_{\alpha_i})$ is evaluated with at most $n$ multiplications.
This is a recursion tree whose nodes are evaluations of some $C^{(i)}_{U}$ at some point.

\emph{The number of calls.}
Fix a root call at stage $j$. Each call in its recursion tree is specified by its stage $i\le j$, its support $U_i\subseteq[n]$, and the forward choices from $U_i$ to the root.
A small support is carried forward in just one way. At a large support $U_k$, put $s_k=|S(U_k)|$. There are at most $2^{s_k}$ choices for $J$ and $4^{s_k}$ choices for $(\xi,\sigma)$.
By the proof of Lemma~\ref{lem:invariants}, $|U_{k+1}|-1<\tfrac{127}{128}(|U_k|-1)$ at every large step. Once a support is small it stays small, so the sum of $s_k$ over the large steps of any chain is at most $R+128n$.
For fixed $i$ and $U_i$, encode each large step by the $3s_k$ bits specifying $J,\xi,\sigma$. The current support determines how many bits to read, and the chain ends at stage $j$, so the encodings are prefix-free. There are at most $8^{R+128n}$ such chains.
Summing over $i$ and $U_i$ bounds the total number of calls by $(R+1)2^n8^{R+128n}=2^{O(n)}$.

\emph{The cost of a node.}
Every large step adjoins two truncated variables.
So all values are taken in algebras of the form $K[\zeta_1,\varepsilon_1,\dots,\zeta_k,\varepsilon_k]/(\zeta_i^{3n+1},\varepsilon_i^{d_i+1})$ with $k\le R+1$ and $d_i\le n$, whose dimension over $K$ is at most $((3n+1)(n+1))^{R+1}=2^{O(\log^2n)}$.
An element is stored as its vector of coefficients, and an addition or a multiplication takes time polynomial in the dimension and in $w\le n$.
At a node for stage $i+1$ we compute, for every pair $(\xi,\sigma)$ that is needed, the point $Y^{\xi\sigma}$: each of its $|\Lambda_i|\le n(1+nw)^R=2^{O(\log^2n)}$ coordinates takes $O(sw+d)$ operations in the algebra, by the definitions of $B^\sigma_\gamma$ and $\hphi$.
Afterwards we combine the returned values according to~\eqref{eq:time-step}.
So the work at a node, apart from the recursive calls, is $2^{O(\log^2n)}$ per child, plus $2^{O(n)}$ for enumerating the pairs $(T,J)$.

Altogether the time is $2^{O(n)}\cdot2^{O(\log^2n)}=2^{O(n)}$.
\end{proof}

\begin{proof}[Proof of Theorem~\ref{thm:structure}\textup{(v)}]
The Fourier coefficients $\widehat f(T)$ are obtained from the truth table with $O(n2^n)$ field operations by the fast Walsh--Hadamard transform, and the public parameters are computed in time $2^{O(n)}$ by Proposition~\ref{prop:time-params} below.

The vector $c_f(\rho)$ consists of the $|\cT|\le2^n$ values $C^{(R)}_T(\rho)$, that is, of values at the point $X_\gamma=\gamma(\rho)$ of $K^{\Lambda_R}$; apply Lemma~\ref{lem:time-value} with $\mathcal{A}_0=K$.

By~\eqref{eq:update}, $a_f(\tau)=\sum_{j<R}\sum_{|T|\ge\tst}\chi_{T_0}(u)\Pub_T(\tau)$, where $\Pub_T$ is formed from $C^{(j)}_T$.
By~\eqref{eq:pub} and~\eqref{eq:eval},
\[
  \Pub_T(\tau)=\chi_S(u)\sum_{\sigma\in\zo^s}\sum_{e=0}^{d}z_\sigma^{2(d-e)}\sum_{m=0}^{3n}\mu_m(u_S\oplus\sigma)\,[\zeta^m\varepsilon^e]\;C^{(j)}_T\Bigl(\bigl(\zeta\,\hphi(z_\sigma,y^\sigma_\gamma;\varepsilon)\bigr)_{\gamma\in\Lambda_j}\Bigr),
\]
where $z_\sigma=z(u_S\oplus\sigma)$ and $y^\sigma_\gamma\in K$ is computed from the words by~\eqref{eq:y}.
So $a_f(\tau)$ is determined by one value of $C^{(j)}_T$ in $K[\zeta,\varepsilon]/(\zeta^{3n+1},\varepsilon^{d+1})$ for each $j<R$, each large $T$ and each $\sigma\in\zo^s$, that is, by at most $R\,4^n$ values, each of which is computed in time $2^{O(n)}$ by Lemma~\ref{lem:time-value}.
\end{proof}

\subsection{The public parameters}\label{sec:time-params}

The protocol uses the prime $p$ and, for every admissible $s$, the coefficients $\theta^{(s)}$ and the measures $\mu_{s,m}$, $0\le m\le3n$, of the correlation lemma (Lemma~\ref{lem:correlation}).
All of them depend only on $n$.

\begin{proposition}\label{prop:time-params}
A prime, linear forms and measures as in the \hyperref[lem:correlation]{correlation lemma} can be computed in time $2^{O(n)}$.
\end{proposition}

\begin{proof}
\emph{Weights.}
Fix an admissible $s=2b$ and use the notation of Section~\ref{sec:correlation}.
By the proof of Proposition~\ref{prop:rational-tables}, it suffices to find $\omega\in\{0,\dots,M-1\}^b$ with $\sum_r\|G_r-a\,\mathrm{Id}_H\|_{\mathrm F}^2<a^2$.
Let $\psi(W)=\bigl(\sum_{I\in\mathcal{I}}\chi_I(W)\bigr)^2$ for $W\in\zo^b$ and
\[
  \Phi(\omega)=\sum_{r}\|G_r\|_{\mathrm F}^2=\sum_{X,X'\in\zo^{b}}\psi(X\oplus X')\cdot\ind{\omega\cdot X\equiv\omega\cdot X'\ (\mathrm{mod}\ M)} ,
\]
where the second equality is obtained by expanding the squares of the entries $\sum_{X\in F_r}\chi_I(X)\chi_{I'}(X)$.
Since the trace of $G_r$ is $H|F_r|$ and $\sum_r|F_r|=2^b=aM$, we have $\sum_r\|G_r-a\,\mathrm{Id}_H\|_{\mathrm F}^2=\Phi(\omega)-aH2^b$.
So we need $\Phi(\omega)<\Phi_0:=a^2+aH2^b$, and Lemma~\ref{lem:frobenius} says that $\mathbb{E}_\omega\Phi(\omega)<\Phi_0$.
Given $\omega_1,\dots,\omega_i$, the event $\omega\cdot X\equiv\omega\cdot X'$ has probability $1/M$ if $X$ and $X'$ differ in a coordinate larger than $i$, because that coordinate of $\omega$ is uniform and is multiplied by $\pm1$, and it is determined otherwise.
So conditional expectations of $\Phi$ are computed exactly in time $2^{O(b)}$, and choosing $\omega_1,\dots,\omega_{b}$ one at a time, without increasing the conditional expectation, yields suitable weights in time $2^{O(b)}$ (the method of conditional expectations).

\emph{Prime.}
With the weights fixed, compute the integer matrices $G_r$ for all admissible $s$ and all $r<M_s$.
By the proof of the \hyperref[lem:correlation]{correlation lemma}, a prime $p>4n$ is suitable as soon as none of these matrices is singular modulo $p$, and fewer than $2^{n/2+1}$ primes fail this test.
So we try the primes $p>4n$ in increasing order; each test is a Gaussian elimination on matrices of order at most $2^{3n/16}$, and a suitable prime $p\le2^n$ is found after at most $2^{O(n)}$ steps.

\emph{Measures.}
Given $p$ and the coefficients $\theta^{(s)}$, compute the measure $\mu_{s,m}$ by evaluating the formula in Remark~\ref{rem:correlation-explicit} modulo $p$. This requires the vectors $\sigma_r=V_r^{\mathsf T}G_r^{-1}e_\emptyset$, the measures $\nu_r$ and their alternating sum.
Alternatively, solve the linear equations~\eqref{eq:M1},~\eqref{eq:M2} over $\Fp$ for the $2^s$ weights $\mu_{s,m}(q)$. It suffices to impose~\eqref{eq:M2} for monomials $Q$.
Both take time $2^{O(s)}n^{O(1)}$.
\end{proof}

\begin{remark}\label{rem:time-practical}
The exponents hidden in $2^{O(n)}$ are large, and so are the constants of the protocol: with $\tst=128(\lceil\log n\rceil+2)$ the reduction phase is non-trivial only for $n\ge1664$.

The PSM encoders and decoder and the PIR servers run in time polynomial in $N=2^n$ (the length of the truth table of $f$). For each code in Section~\ref{sec:app}, any specified codeword symbol can likewise be computed in time polynomial in $N$.
\end{remark}

\bibliographystyle{alpha}
\bibliography{mybib,v2/refs}

\appendix
\section{A first protocol with communication \texorpdfstring{$2^{O(\log^3n)}$}{2\textasciicircum O(log\textasciicircum 3 n)}}\label{sec:first-protocol}\label{app:char2}

This appendix describes our first protocol, which works over the fields $\mathbb{F}_{2^s}$.
Its messages are masked products for all sets of $s=O(\log n)$ players, which is the reason for the larger bound. We prove the binary decoding identity of Theorem~\ref{thm:char2-identity} using this protocol.

\subsection{Notation of this appendix}

We will be trying to use vector notation for vectors and also elements of the field $\mathbb{F}_{2^s}$ (which we will be viewing as vectors over $\mathbb{F}_2$ with additional operation of multiplication on them).

In particular, we will be denoting standard basis vectors in $\mathbb{F}_2^n$ by $\vec{e}_i$.

We will also try to denote bits known to players by Greek letters.

We use $u^S$ to denote $\prod_{i \in S} u_i$, with $u^\emptyset=1$.

\subsection{Building blocks of the proof}

In this section we will describe the key lemmas behind the proof.

We start with a pretty standard fact that we will be using repeatedly in the proof. The protocol in the lemma describes how to send the referee the value of the function that is only known to the players.

\begin{lemma} \label{lem:secret-function}
    Suppose there is a secret function $h \colon \{0,1\}^s \to \{0,1\}$ that is known to $s$ players, but not the referee. The players additionally have individual bits $x_1, \ldots, x_s$. There is a protocol that allows players to privately send messages to the referee so that the referee can compute $h(x_1,\ldots, x_s)$. The communication and fresh randomness are $\mathcal O(s^22^s)$, and the messages can be simulated from the delivered value alone. The same bounds hold for $h$ taking values in $\mathbb F_{2^s}$.
\end{lemma}

\begin{proof}
    The proof here is pretty standard. For example, we can go through permutation branching programs. For each $\vec{a} \in \{0,1\}^s$ and each $b\in\{0,1\}$ create a state $(\vec{a},b)$ on each layer of the branching program. Each player $i$ except for the last one will be sending the state $(\vec{a},b)$ to the state $(\vec{a}+x_i\vec{e}_i,b)$. The last player sends $(\vec{a},b)$ into $(\vec{a}+x_s\vec{e}_s,b + h(\vec{a}+x_s\vec{e}_s))$. Then, if the first player starts in $(\vec{0},0)$, the last player ends in $(\vec{x},h(\vec{x}))$.

    Now, players can send the parts of the resulting branching programs computation to the referee. For that they send permutations between their layers, but also mask them by independent uniform renamings of the states at each layer. The first player additionally sends the renamed starting state and the last player sends $b$-labels for all states in the final layer.

    Note, that the whole role of the bit $b$ is to hide the balance of outputs of $h$: for the last player exactly half of the states will have label $1$.
    Given just the output bit, a simulator chooses a uniform starting name and independent uniform transition permutations. It follows this path and chooses a uniform balanced final labeling that assigns the prescribed bit to its endpoint. This has the distribution of the real messages: conditioned on all the transition permutations, the initial renaming remains uniform, and so does the final renaming subject to taking the actual endpoint to the named endpoint once the starting name is fixed.

To implement the lookup with the stated number of independent fair bits, apply Lemma~\ref{lem:lookup} with $A=\mathbb F_2^s$, player $i$ contributing $x_i\vec e_i$. Their sum is the address $\vec x$. For outputs in $V=\mathbb F_2$ or $V=(\mathbb F_{2^s},+)$, the communication is $s^2+((s-1)2^s+1)\log_2|V|$ bits, and the number of fresh bits is at most this large. The simulator of that lemma works for every table $h$.
\end{proof}

\begin{lemma}\label{lem:function-from-monomials}
    Let $\mathcal T_s=\{T\subseteq[n]:|T|\le s\}$, with $s\ge1$. Suppose the players share bits $c_T$ for $T\in\mathcal T_s$ and player $i$ holds $u_i$. There is a perfectly private protocol with communication and fresh randomness $O(|\mathcal T_s|s^2 2^s)$ that allows the referee to compute $\sum_{T\in\mathcal T_s}c_Tu^T$.
\end{lemma}
\begin{proof}
Let $\mathcal{T}_s = \{T \subseteq [n]: |T| \leq s\}$. The players use fresh randomness to generate uniform bits $d_T$ for $T \in \mathcal{T}_s$ subject to $\sum_T d_T = 0$. Then define
\begin{equation*}
    W_T = d_T + c_Tu^T,
\end{equation*}
where $c_T$ is the shared coefficient of $u^T$.

For $T \neq \emptyset$, the players in $T$ deliver $W_T$ using the protocol in Lemma~\ref{lem:secret-function}. Each lookup uses the table $y\mapsto d_T+c_T\prod_{i\in T}y_i$ and independent fresh coins. Player 1 sends $W_\emptyset$.

Then the referee outputs

\begin{equation*}
    \sum_T W_T = \sum_T c_T u^T + \sum_T d_T = \sum_T c_Tu^T.
\end{equation*}
Correctness of the protocol follows from the correctness of the protocol in Lemma~\ref{lem:secret-function}. The cost of this protocol is the cost of the protocol from Lemma~\ref{lem:secret-function} multiplied by $|\mathcal{T}_s|$, giving $O(|\mathcal T_s|2^{s}s^2)$.
Finally, to see that the protocol is perfectly private, observe that for fixed inputs $\vec u$ and shared coefficients, the vector whose entries are $c_Tu^T$ for each $T \in \mathcal{T}_s$ is a fixed vector with sum $\sum_T c_Tu^T$. Adding the independent uniform zero-sum vector whose entries are $d_T$ for each $T \in \mathcal{T}_s$ yields the vector whose entries are $W_T$ for each $T \in \mathcal{T}_s$, which is uniform over all vectors with sum $\sum_T c_Tu^T$, as desired.
The simulator samples this vector from its sum, sends $W_\emptyset$, and simulates each lookup independently from its $W_T$.

\end{proof}

Next we are going to prove two key lemmas needed for the argument. But before that we will outline the general framework.

\subsubsection{General framework outline}

We are building a protocol to compute a function $f \colon \{0,1\}^n \to \{0,1\}$. We denote the $i$th player's input by $x_i$. First, the players collectively generate $\alpha_1,\ldots, \alpha_n \in \{0,1\}$ uniformly at random and each of them sends $u_i = x_i + \alpha_i$ (all additions are modulo 2) to the referee.

Throughout the argument we will be distinguishing information that is known to all of the players (but not the referee) and the information that is known to the referee (but not necessarily to all of the players). So far, the players' information is $\vec{\alpha}$ and the referee's information is $\vec{u}$.

Now, the goal of the players is to communicate the function
\begin{equation} \label{eq:function}
f(u_1+\alpha_1, \ldots, u_n+\alpha_n).
\end{equation}
We expand this function as a polynomial over $u_1,\ldots, u_n$ and $\alpha_1,\ldots, \alpha_n$, collect terms with the same $u$ factors, and consider each monomial individually.

We note that it is easy to (privately) compute monomials that have low degree $s$ in $\vec{u}$ variables. Indeed, for that we can just use Lemma~\ref{lem:secret-function}: there are $s$ players who each know an individual variable $u_i$, and all players know the $\vec{\alpha}$-coefficient of the monomial, thus all players know the function of $\vec{u}$ that they are trying to compute. If $s$ is polylogarithmic in $n$, then the protocol in Lemma~\ref{lem:secret-function} is efficient enough.

Thus, if the polynomial for function~\eqref{eq:function} has low degree, then we can compute it efficiently. Indeed, we can compute the value of each monomial, additionally masking their values by additional random bits using the procedure in Lemma~\ref{lem:function-from-monomials}.

Thus, we need to address monomials with large $\vec{u}$-degree. The next lemma makes the first step in this direction showing how to substitute a monomial by a value computable by the referee and monomials of much lower $\vec{u}$-degree at the cost of introducing more random bits shared by players and more bits sent to referee. The drawback of this lemma is that the protocol in it is efficient only for small $\vec{u}$-degree. We will need an additional lemma to make it applicable to large-degree polynomials.

\subsubsection{Reducing monomial degree}

Let $d \geq 1$, and denote $s=2d$. Consider a field $\mathbb{F}_{2^s}$.
It is convenient to think of this field as a vector space over $\mathbb{F}_2$ endowed with multiplication.
Moreover, it is convenient to think of vectors of $\mathbb{F}_2^s$ as elements of $\mathbb{F}_{2^s}$.
Consider standard basis vectors $\vec{e}_1,\ldots, \vec{e}_s$ as elements of $\mathbb{F}_{2^s}$. Note that they are linearly independent. Finally, fix a $\mathbb{F}_2$-linear functional $F\colon \mathbb{F}_{2^s} \to \mathbb{F}_2$, such that $F(1)=1$ (and clearly $F(0)=0$). For the evaluation algorithm we take $F(z)=\operatorname{Tr}(\vartheta z)$, where $\operatorname{Tr}$ is the field trace to $\mathbb F_2$ and $\operatorname{Tr}(\vartheta)=1$. Such a $\vartheta$ exists since the trace is a nonzero $\mathbb F_2$-linear map.

Let $r = 2^{d} - 1$, $t = 2^d + 1$. Then $rt = 2^{s} - 1$.

Denote $u^S = \prod_{i \in S} u_i$ for $S = \{i_1<\cdots<i_s\}$. Suppose we want to compute a monomial $u^S \prod_{\gamma\in \Gamma} \gamma$, where $\Gamma=(\gamma_1,\ldots,\gamma_m)$ is the list of random bits generated by players that are participating in the monomial (initially these are bits from $\vec{\alpha}$, but later we will add more random bits like that). Products over $\Gamma$ are over its positions, with repeated bits retained and the empty product equal to $1$. We will be assuming that $|\Gamma|=m \leq t$, which will always be the case in our construction.

Introduce the vector
\[
\vec{z}_S = \sum_{j=1}^s \vec{e}_j (1 + u_{i_j}),
\]
and observe that it is computable by the referee for all $S$.

\begin{claim}
\label{claim:helpful-identities}
    \begin{enumerate}
        \item $\vec{z}_S = \vec{0}$ iff $u^S=1$,
        \item $\vec{z}_S^{2^s - 1} = 1 + u^S$.
    \end{enumerate}
\end{claim}
\begin{proof}
    To see the first item, $u^S=1$ iff for all $j$ we have $u_{i_j}=1$ iff $\vec{z}_S = \vec{0}$.
    For the second one, note that $2^s-1$ is the order of the multiplicative group of $\mathbb{F}_{2^s}$, so for any non-zero element $a$ of the field, $a^{2^s-1} = 1$.
\end{proof}

Now we are ready to present the next step of the protocol. For each $S$ of size $s$ and for each of the currently available hidden bits $\gamma$, players do the following once per $(S,\gamma)$ in the stage:
\begin{enumerate}
    \item Use their shared randomness to make a fresh uniform element $\vec{\beta}_{S,\gamma} \in \mathbb{F}_{2^s}$.
    \item Send to the referee the following element of $\mathbb{F}_{2^s}$:
\begin{equation} \label{eq:new-messages}
    \vec{v}_{S,\gamma} = \vec{\beta}_{S,\gamma} + \gamma \vec{z_{S}}^r.
\end{equation}
\end{enumerate}

Note, that to send this, players need to use the protocol in Lemma~\ref{lem:secret-function} with a field-valued output, since the function on the right-hand side depends on several bits of $u$. The protocol is efficient for small $s$.

Note that the referee can compute the following bit, since it only depends on $\vec{u}$ and $\vec{v}_{S,\gamma}$, for various $S$ and $\gamma$:
\begin{equation} \label{eq:referee-computes}
    p_{S,\Gamma} = F\left((\vec{z}_{S}^r)^{t-m} \prod_{\gamma \in \Gamma}\vec{v}_{S,\gamma}\right).
\end{equation}

Here we take $0^0=1$. The upshot of this is given by the following lemma, which gives us a way to express the monomial $u^S\prod_{\gamma \in \Gamma}\gamma$ as sum of a bit the referee can compute and monomials with low $\vec{u}$-degree.

\begin{lemma}\label{lem:degree-reduction}
    \[
    p_{S,\Gamma}=u^S\prod_{p=1}^m\gamma_p+e_{S,\Gamma},
    \]
    where $e_{S,\Gamma}$ consists only of monomials supported on $S$ of $\vec u$-degree at most $d$. Each of these monomials has at most $m$ hidden factors, drawn from the bits of $\Gamma$ and the coordinates of their pads $\vec\beta_{S,\gamma_p}$.
\end{lemma}

\begin{proof}
Substitute the expression for $\vec{v}_{S,\gamma}$ from~\eqref{eq:new-messages} into~\eqref{eq:referee-computes} and expand the product. Consider the resulting terms according to the number $j$ of positions at which a pad is selected.

If $j=0$, the corresponding term simplifies to
\[
\begin{aligned}
F\left((\vec z_S^r)^{t-m}\prod_{\gamma\in\Gamma}(\gamma\vec z_S^r)\right)
 &=F\left(\vec z_S^{rt}\prod_{\gamma\in\Gamma}\gamma\right)\\
 &=F\left((1+u^S)\prod_{\gamma\in\Gamma}\gamma\right)
 = u^S\prod_{\gamma\in\Gamma}\gamma+\prod_{\gamma\in\Gamma}\gamma ,
\end{aligned}
\]
where the penultimate equality follows from Claim~\ref{claim:helpful-identities} and the last equality follows from the facts that $(1+u^S) \prod_{\gamma \in \Gamma}\gamma \in \{0, 1\}$ and $F(b) = b$ for $b \in \{0, 1\}$.

Thus, we get the desired term plus another term that has zero $\vec{u}$-degree.

If $j=m=t$, then we get
\[
F\left(\vec{z}_{S}^0 \prod_{\gamma \in \Gamma}\vec{\beta}_{S,\gamma}\right)=
F\left(\prod_{\gamma \in \Gamma}\vec{\beta}_{S,\gamma}\right),
\]
which also does not depend on $\vec{u}$. Since field multiplication is bilinear in the basis coordinates, the expansion has degree at most $m$ in the hidden bits.

It remains to consider the case of $0 < j < t$. In this case, we get
\[
F\left(\vec{z}_{S}^{r(t-j)} \prod_{\gamma\in\Gamma\setminus\Gamma'}\gamma\prod_{\gamma \in \Gamma'}\vec{\beta}_{S,\gamma}\right)
\]
where $\Gamma'$ records the positions where we selected a pad, so $\Gamma' \subseteq \Gamma$ with $|\Gamma'|=j$. Denoting $w = t-j$, we get that the power on $\vec{z}_S$ is $rw$ and $0 < w \leq t-1 = 2^d$.

Observe that
\[
rw = 2^dw - w = 2^d(w-1) + \left( 2^d - 1 - (w-1) \right).
\]
This means that $rw$ has a $2d$-bit binary representation of a nice form: the most significant $d$ bits contain the binary representation of $w-1$ and the least significant $d$ bits contain the same representation, but inverted. In particular, binary representation of $rw$ has weight exactly $d$. Denote
\[
rw = \sum_{i \in D} 2^i,
\]
for some $D \subseteq \{0,\ldots,2d-1\}$ of size $d$. Thus,
\[
\vec{z}_{S}^{rw} = \prod_{i \in D} \vec{z}_{S}^{2^i}.
\]
Note that $G(x) = x^{2^i}$ is a linear operator on $\mathbb{F}_{2^s}$ over $\mathbb F_2$. Since $\vec{z}_S$ itself is an affine function of $\vec{u}$, we get that each monomial
\[
\vec{z}_{S}^{rw} \prod_{\gamma \in \Gamma'}\vec{\beta}_{S,\gamma} = \prod_{i \in D} \vec{z}_{S}^{2^i}\prod_{\gamma \in \Gamma'}\vec{\beta}_{S,\gamma}
\]
is a polynomial of degree at most $d$ in variables $u_{i_j}$ for $i_j \in S$. The remaining product of the $m-j$ old bits is independent of $\vec u$. Each term contains at most $j$ pad coordinates and $m-j$ old bits, and the linear functional $F$ preserves both degree bounds.
\end{proof}

With this lemma in hand the referee can substitute the monomial $u^S \prod_{\gamma\in \Gamma} \gamma$ by
\[
p_{S,\Gamma} + e_{S,\Gamma}
\]
and proceed to working on monomials of lower degree.

\subsubsection{Extension to high-degree monomials}

The drawback of the argument in the previous section is that it is only efficient for monomials of relatively small $\vec{u}$-degree $s$. This section is devoted to extending it to polynomials of arbitrary degree.

We will use the following lemma in this step.

\begin{lemma} \label{lem:high-deg-reduction}
    Consider a commutative algebra $\mathcal A$ over $\mathbb{F}_2$ equipped with a measure $\mu \colon \mathcal A \to \mathbb{R}_{\geq 0}$ satisfying $\mu(0)=0$ and
    \begin{equation*}
        \mu(\alpha x+\beta y) \leq \max(\mu(x),\mu(y)) \qquad\text{and}\qquad \mu(xy)\leq \mu(x)+\mu(y)
    \end{equation*}
    for all $x,y \in \mathcal A$ and $\alpha, \beta \in \mathbb{F}_2$.

    Suppose we have $\gamma_1,\ldots, \gamma_m \in \mathbb{F}_2$ and the family $u_1,\ldots, u_n \in \mathcal A$ with $\mu(u_i)=s$ for all $i$ and for some $s \in \mathbb{N}$. For any $i \in [m]$ and $j \in [n]$, denote
    \[
    y_{ij} = \gamma_i u_j + e_{ij}
    \]
    for some $e_{ij} \in \mathcal A$ with $\mu(e_{ij}) \leq s/2$.

    Whenever $m\leq n/8$, every function $h \colon \mathbb{F}^m_2 \to \mathbb{F}_2$ admits a polynomial $g \colon \mathcal{A}^{mn} \times \mathcal{A}^n \to \mathcal{A}$, depending only on $h,m,n$, such that
    \[
    g(y,u) = h(\gamma) \prod_{i=1}^n u_i + e,
    \]
    where $\mu(e) \leq (1-1/256)ns$.
\end{lemma}

Before we prove this lemma, let us briefly discuss why it is useful. For $\mathcal{A}$, we have the algebra of Boolean polynomials over $\mathbb{F}_2$ and the measure $\mu$ is just the $\vec{u}$-degree of the polynomial. In our setting, $u_j$ stands for the product of the public variables in block $j$, and $\gamma_i$ for the product of the hidden bits in group $i$. The referee can compute each $u_j$ and, by the previous section, can also compute $y_{ij}$ without knowing $\gamma$. We apply the lemma pointwise in the hidden bits, taking $h(\gamma) = \prod_i \gamma_i$. Then the referee can also compute $g(y,u)$. This allows us to substitute the monomial $\prod_i \gamma_i \prod_j u_j$ by this public value and an error of much lower $\vec{u}$-degree. The same $h$, and hence the same $g$ for given $m,n$, works for every database $f$.

\begin{proof}
    Consider a linear error correcting code over $\mathbb{F}_2$ with message length $m$, code length $n$ and minimum distance at least $\lceil n/32\rceil$. Let $C \in \mathbb{F}_2^{n\times m}$ be the generating matrix of this code. We construct its columns in order. If the columns already chosen span $H$ of dimension $k<m$, exclude the Hamming balls of radius $\lceil n/32\rceil-1$ around all vectors in $H$. Their union has size at most $2^{k+nH_2(1/32)}<2^n$, where $H_2$ denotes binary entropy and $k<m\le n/8$. Adjoin the lexicographically first vector outside the union. Every new vector in the span is the sum of this column with a vector of $H$, so its weight is at least $\lceil n/32\rceil$. Enumerating the candidates and the current span at each step takes $2^{O(n)}$ time in total.

    For each $i \in [n]$ compute $Y_i=\sum_{j=1}^m C_{ij}y_{ji} = (C \gamma)_i u_i + E_i$,
    where $E_i=\sum_{j=1}^m C_{ij}e_{ji}$ has $\mu(E_i) \leq s/2$.

    Put $b=\lfloor n/128\rfloor$. The Hamming balls of radius $b$ centered at the codewords are disjoint, since $2b<\lceil n/32\rceil$. Let $D(z) \in \mathbb F_2[z_1,\ldots,z_n]$ be the unique multilinear polynomial which equals $h(a)$ in the ball around $Ca$ for each $a\in\mathbb F_2^m$ and equals zero outside these balls. Denote $D(z)=\sum_S d_S\prod_{i\in S} z_i$. This fixes $D$ before $\gamma$ is chosen. Its coefficients can be computed from the truth table of $h$ in $2^{O(n)}$ time by tabulating $D$ and applying the multilinear expansion.

    Now let
    \[
    g(y,u) =
    \sum_{S} \left( d_{S} \prod_{i \in S} Y_i \prod_{i \notin S} u_i\right) =
    \sum_{S} \left( d_{S} \prod_{i \in S} \left((C \gamma)_i u_i + E_i\right) \prod_{i \notin S} u_i\right).
    \]
    Expand the polynomials thinking of $u_i$ and $E_i$ as variables. The monomials that do not contain any $E_i$ give us
    \[
    \left(\prod_{i \in [n]} u_i \right) D(C\gamma) = h(\gamma) \prod_{i \in [n]} u_i.
    \]
    It remains to show that the other monomials have low $\mu$-measure. Collect the terms that use $E_i$ precisely for $i\in T$. Their contribution is
    \[
    \left(\prod_{i \in T} E_i \right)\left(\prod_{i \notin T} u_i \right) \left( \sum_{S \supseteq T} d_S \prod_{i \in S \setminus T} (C \gamma)_i \right).
    \]
    The last factor is precisely the derivative $\partial_{T} D(C\gamma)$. An alternative expression for this derivative is
    \[
    \partial_{T} D(C\gamma) = \sum_{I \subseteq T} D\left(C\gamma + \sum_{i \in I} \vec e_i\right),
    \]
    as one can check on each multilinear monomial. Here $\vec e_i$ is the standard basis vector with a $1$ in coordinate $i$. If $0<|T|\le b$, all points in this sum are in the ball around $C\gamma$, so the $2^{|T|}$ summands are equal and cancel over $\mathbb F_2$.

    Every surviving error term thus has $|T|>n/128$. Its product has one factor for each block, either $E_i$ of measure at most $s/2$ or $u_i$ of measure $s$. By subadditivity under multiplication its measure is at most $(n-|T|)s+|T|s/2\le (1-1/256)ns$. The same bound holds for the sum of these terms, as required.
\end{proof}

\subsection{Finalizing the proof}

In this section we outline the overall protocol.

As we discussed before, players want to communicate $f(x_1, \ldots, x_n)$ to the referee. They generate random bits $\alpha_1,\ldots, \alpha_n$ and send to the referee $u_i = \alpha_i + x_i$ for all $i$.
Now the goal is to compute
\[
f(u_1+\alpha_1, \ldots, u_n+\alpha_n),
\]
and the players together with the referee represent this function as a polynomial in $\vec{u}$ and $\vec{\alpha}$. Then they repeatedly consider monomials that have $\vec{u}$-degree greater than some threshold. Initially the public sum is zero. In each stage the players deliver the words~\eqref{eq:new-messages} for all such monomials in parallel. The available hidden bits initially consist of $\alpha_1,\ldots,\alpha_n$. The players retain them and add the $s$ bits of each new pad for the next stage. All messages can be sent simultaneously, since each player knows her own $u_i$ and the lookup tables depend only on the shared randomness.

We fix the parameters and keep track of the hidden factors. Let
\[
 R=512\lceil\log_2(n+1)\rceil,\qquad H_j=n17^j,\qquad
 d=\lceil\log_2 H_R\rceil,\qquad s=2d,\qquad t=2^d+1.
\]
Thus $s=O(\log(n+2))$. Write a monomial as $u^U\prod_{p=1}^{h}\gamma_p$, keeping the hidden factors in order, including repeated occurrences. Initially their order is increasing in the index of $\alpha_i$, and $h\le H_0=n$. This convention lets us apply the same rule to all monomials with the same public support $U$ and hidden length $h$.

Let $k=|U|$. Leave the monomial unchanged if $k<8s$. Otherwise, take the first $Bs$ indices of $U$ in increasing order and split them into $B=\lfloor k/s\rfloor$ blocks $S_1,\ldots,S_B$ of size $s$. Denote the remaining indices by $U_0$. Split the $h$ hidden positions into $q=\lfloor B/8\rfloor$ consecutive groups as evenly as possible, taking the longer groups first. Empty groups have product one. Each group has size at most $m=\lceil h/q\rceil$. Since $q\ge B/16$ and $B\le n$, if $h\le H_j$ then
\[
 Bm\le 16H_j+B\le H_{j+1}\le H_R<t .
\]
Thus every use of~\eqref{eq:referee-computes} satisfies its hypothesis on the number of factors.

For each public block and each hidden group, Lemma~\ref{lem:degree-reduction} gives the referee an approximation to their product with error of $\vec u$-degree at most $s/2$. Apply Lemma~\ref{lem:high-deg-reduction} to these approximations, using the product function on the $q$ group bits. Multiply its public value $g$ by $u^{U_0}$ and add the result to the referee's sum. Write $P_{U,W}$ for this public contribution when the hidden list is $W=(\gamma_1,\ldots,\gamma_h)$. After substituting the honest words~\eqref{eq:new-messages}, the difference between the original monomial and $P_{U,W}$ has public degree at most
\[
 |U_0|+(1-1/256)Bs=k-Bs/256\le(1-1/512)k .
\]
This holds for every assignment of the hidden bits. To form the next residual, take its multilinear coefficients in $\vec u$ through this cutoff. The coefficient of each retained support $T$ comes entirely from $P_{U,W}$, since $T\subsetneq U$ and subtraction is addition in $\mathbb F_2$. Each term of $g$ uses at most one approximation per block, so the new hidden lists have length at most $Bm\le H_{j+1}$. In expanding a product we keep the factors of each old position together, in increasing order of the blocks that use it, and emit the positions in their old order. Only the public variables need to be multilinearized. The calculation below describes this expansion explicitly.

After $R$ stages every residual monomial has public degree less than $8s$, since $n(1-1/512)^R<1$. Let $\rho$ consist of $\vec\alpha$ and all the pads and let $\tau_2(x,\rho)$ consist of $\vec u$ and the delivered field words, in the same order. The auxiliary randomness and transcripts of the lookups are excluded from these tuples. With $P_f$ the accumulated public value and $c_{f,T}$ the sum of the residual hidden products at support $T$, we have
\[
 f(x)=P_f(\tau_2(x,\rho))+\sum_{|T|<8s}c_{f,T}(\rho)u^T .
\]
The initial monomial coefficients are linear in the truth table of $f$ by Boolean M\"obius inversion. All subsequent replacements act separately on each monomial by a rule fixed independently of $f$. Hence $P_f$ and each $c_{f,T}$ are $\mathbb F_2$-linear in $f$. There are $b_2\le(n+1)^{8s}=2^{O(\log^2(n+2))}$ terminal supports.

We are ready to bound the amount of communication. On each iteration of the construction the players generate a group of $s$ bits for each subset $S\subseteq[n]$ of size $s$ and for each previously generated hidden bit. If we denote by $N_j$ the number of hidden bits available at the start of stage $j$, then
\[
 N_0=n,\qquad N_{j+1}=N_j+N_j s\binom ns .
\]
The seed and prefix each contain $L_2=N_R=2^{O(\log^3(n+2))}$ bits, since $\binom ns \leq n^s = 2^{O(\log^2(n+2))}$ and the number of iterations is logarithmic. For fixed $x$, the map from seed to prefix is a bijection: recover $\vec\alpha=\vec u+x$, then recover every pad from its word~\eqref{eq:new-messages} using the previously recovered bits. In particular the prefix is uniform. This proves parts~\textup{(i)--(iii)} of Theorem~\ref{thm:char2-identity}.

For the PSM protocol, each field word costs $O(s^2 2^s)$ bits of communication and fresh randomness by Lemma~\ref{lem:secret-function}. The players privately deliver the terminal sum with Lemma~\ref{lem:function-from-monomials} at cost $2^{O(\log^2(n+2))}$. Thus total communication and randomness are $2^{O(\log^3(n+2))}$. To simulate, sample the uniform prefix, simulate each word lookup on its delivered value, and simulate the terminal protocol on $f(x)+P_f(\tau_2)$. For fixed $x$ and prefix, all masks and pads are determined. The lookup coins and the terminal coins are independent, so the simulated transcripts have the correct joint law.

\paragraph{Evaluation from the truth table.}
For part~\textup{(iv)} of Theorem~\ref{thm:char2-identity}, we need to compute $P_f$ and $c_f$ without listing all hidden monomials. At stage $j$, collect the terms with public support $U$ and hidden length $h$, writing $a_W$ for the coefficient of the ordered list $W$. Let $\Lambda_j$ be the available hidden labels. For maps $\phi_p:\Lambda_j\to\mathbb F_{2^s}$, one per position, we evaluate
\[
 \sum_{W} a_W\prod_{p=1}^h\phi_p(W_p).
\]
At stage zero the multilinear coefficients of $f$ take $O(n2^n)$ bit operations to compute. Expanding $\prod_{i\in A}(u_i+\alpha_i)$ for each initial monomial gives all the initial terms in at most $3^n$ operations up to a polynomial factor. This computes any requested stage-zero value.

Consider an active support $U$ and a retained support $T\subsetneq U$. By Boolean M\"obius inversion the coefficient of $u^T$ contributed by $W$ is the sum of $P_{U,W}$ at the public inputs supported inside $T$, with the honest word formula substituted. Fix one such input $v$. Expand $g$ as in the proof of Lemma~\ref{lem:high-deg-reduction}: choose a monomial of $D$, and for every selected block $S$ choose one hidden group from the row of $C$ and one Frobenius index $e$ from $F(y)=\sum_{e=0}^{s-1}(\vartheta y)^{2^e}$. All factors independent of the labels are scalars. A position carrying label $\gamma$ in the chosen group contributes the linear form
\[
 (\vec\beta_{S,\gamma}+\gamma\vec z_S(v)^r)^{2^e}
 =\sum_{a=1}^s\vec e_a^{\,2^e}\beta_{S,\gamma}[a]
   +(\vec z_S(v)^r)^{2^e}\gamma .
\]
Here $\beta_{S,\gamma}[a]$ is the $a$th binary coordinate of the pad for this stage. Each old position emits one such form for every block using its group. The new length and the slots occupied by the forms depend only on the group and block choices. The order fixed above is independent of the Frobenius exponents. Consequently the coefficient of each emitted word is binary. Indeed, fix one label from each form. In a selected block all coefficients, including the factor $\vartheta(\vec z_S(v)^r)^{t-|\Gamma_i|}$ for its chosen group $\Gamma_i$, are raised to the same $2^e$ power. Summing over $e$ gives their product under the trace, and the choices of $e$ in distinct blocks are independent.

Given maps on the new positions, evaluate each linear form by replacing its labels with the values of the map for its slot. The product of the resulting forms for old position $p$ defines a single map $\phi_p$ on its old label. Thus the contribution of these choices is a scalar times one evaluation at the preceding stage. Sum over predecessor supports and lengths and all choices producing the requested support and length. A terminal term is simply carried forward with its maps restricted to the old labels. To obtain $c_{f,T}(\rho)$, set every terminal map to the value of its label at $\rho$ and sum over lengths. For $P_f(\tau_2)$, sum the public contributions at every active stage. The same expansion of $g$ uses the given words directly: in each selected block the map on an old label takes its given word to its $2^e$-th power. This yields the same preceding-stage evaluations without substituting for the public words.

For an active support of size $k$, all choices of $T$ and $v$ give at most $3^k$ possibilities. The monomial of $D$, the groups and the Frobenius exponents give at most $(1+qs)^B$ more. Since $B\le k/s$ and $\log(qs)=O(s)$, the number of outgoing choices is $2^{O(k)}$. On a chain of active replacements the sum of the public degrees is at most $512n$, by the geometric decrease above. At each stage there are at most $2^n(H_R+1)$ starting pairs of support and length, with $H_R=n^{O(1)}$. Thus there are $2^{O(n)}$ forward choice sequences across all starting stages and pairs, including partial sequences. For a fixed requested evaluation, each call in the backwards recursion is determined by its starting pair and the forward choices leading to that request. At each call we can enumerate the candidate predecessors and their choices in $2^{O(n)}$ time. The positional maps have at most $H_RN_R$ entries and can be formed within the same bound. There are at most $2^{O(n)}$ requested terminal and public values in total.

The code matrices and the coefficient tables of $D$ can be constructed in $2^{O(B)}$ time for each $B$ by the column construction above and Boolean M\"obius inversion. A polynomial basis for $\mathbb F_{2^s}$ and a suitable $\vartheta$ can be found in $2^{O(s)}$ time by enumerating irreducible-polynomial candidates and testing traces. The resulting running time for $P_f$ and $c_f$ is $2^{O(n)}$. Forming the prefix requires just one evaluation of~\eqref{eq:new-messages} per word in stage order, and takes time polynomial in $L_2$. This completes the proof of Theorem~\ref{thm:char2-identity}.

\end{document}